\documentclass[%
 reprint,
 amsmath,amssymb,
 aps,
]{revtex4-2}

\usepackage[hidelinks]{hyperref}

\usepackage{dcolumn}
\usepackage{bm}
\usepackage{amsmath}
\usepackage{amssymb}
\usepackage{graphicx,color,slashed,braket}
\usepackage{bbm}
\usepackage{ifpdf}
\usepackage{comment}
\usepackage{float}
\usepackage{enumitem}
\usepackage{stmaryrd}

\newcommand{\bS}{\mathbf{S}}

  \newcommand{\cN}{\mathcal{N}}
  \newcommand{\cW}{\mathcal{W}}

\newcommand{\bn}{\mathbf n}
\newcommand{\bl}{\boldsymbol\ell}
\newcommand{\bk}{\mathbf k}
\newcommand{\bL}{\mathbf L}
\newcommand{\bd}{\mathbf d}
\newcommand{\bOne}{\mathbf 1}

\newcommand{\be}{\begin{equation}} \newcommand{\ee}{\end{equation}}
\newcommand{\ba}{\begin{eqnarray}} \newcommand{\ea}{\end{eqnarray}}

 \newcommand{\bZ}{\mathbb{Z}}

\def\rmi{{\rm i}}   \def\ii{\rmi} 
  \def\00{{\mathbf{0}}} \def\11{{\mathbf{1}}}
\def\22{{\mathbf{2}}} \def\33{{\mathbf{3}}} 
\def\44{{\mathbf{4}}}  \def\55{{\mathbf{5}}}
\def\66{{\mathbf{6}}}

\makeatletter
\newcommand{\xleftrightarrow}[2][]{%
	\ext@arrow 0055{\leftrightarrowfill@}{#1}{#2}%
} \def\leftrightarrowfill@{%
	\arrowfill@\leftarrow\relbar\rightarrow%
}
\makeatother

\begin{document}

\title{Isolated $\mathcal{N}=1,\,D=4$ Minkowski Vacua}
\author{G. Bruno De Luca}
 \affiliation{LAPTh,\\ Univ.~Savoie Mont Blanc, CNRS,\\ F-74000 Annecy, France}
 \email{deluca@lapth.cnrs.fr}
\author{Muthusamy Rajaguru}
\affiliation{Instituto de F\'isica Te\'orica UAM-CSIC,\\
 C/ Nicol\'as Cabrera 13--15, Campus de Cantoblanco, 28049 Madrid, Spain}
 \email{muthusamy.rajaguru@uam.es}

\date{\today}

\begin{abstract}
We construct isolated four-dimensional $\cN=1$ Minkowski vacua of type IIB string theory, in which all moduli, including one from a twisted sector, are massive and no D3-branes are present. The setting is an orientifold of the $(x^3)^{\otimes 3}\otimes(x^6)^{\otimes 3}$ Landau--Ginzburg orbifold, a non-geometric background without K\"ahler moduli and with a large O-plane charge. We search the space of quantized three-form fluxes with gradient-based optimization, followed by a random walk on the flux lattice, and find $2{,}086{,}650$ inequivalent vacua that saturate the tadpole. 
\end{abstract}

\maketitle

\section{\label{sec:1}Introduction \& Conclusions}
The description of four-dimensional vacua in critical  string theory requires specifying a background for the `internal' fields. The choice of the background defines the spectra and couplings in the four-dimensional theory, with continuous families of inequivalent backgrounds giving rise to scalar moduli. 

For geometric backgrounds, one can construct lower-dimensional vacua by directly solving the higher-dimensional low-energy supergravity equations of motion. Within the regime of validity of the supergravity approximation, this approach has the advantage that a solution automatically  accounts for the backreaction of the physical sources. A complementary approach is to first derive a four-dimensional effective theory that describes fluctuations `near' a given background, and then study the extrema of its scalar potential; at a candidate extremum, the effects of the omitted fields and corrections must be accounted for in establishing the validity of the effective description. A strength of this approach is that a four-dimensional effective field theory might be derived and studied without needing to restrict to backgrounds with a geometric realization. In this work, we study one such case. Specifically, we use world-sheet methods to directly construct the superpotential of a non-geometric type IIB compactification, and study its four-dimensional $\mathcal{N} = 1$ Minkowski vacua.

In the geometric case of  type IIB compactified on a Calabi--Yau orientifold,  
turning on three-form fluxes generates a potential for the axio-dilaton $\tau$ and the complex-structure moduli \cite{Giddings:2001yu,Grimm:2004uq,Grana:2005jc,Douglas:2006es,Blumenhagen:2006ci}, which reads
\begin{equation}
V=e^K \bigl(K^{A\bar{B}} D_A W\,\overline{D_B W}-3|W|^2\bigr),
    \label{eq:potential-geometric}
\end{equation}
where
$K$ is the K\"ahler potential on the space of four-dimensional chiral scalar fields and $K_{A\bar B}=\partial_A\partial_{\bar B}K$ is the metric governing their kinetic terms. The covariant derivative is defined as $D_AW=\partial_AW+(\partial_AK)W$ where $W$
is the Gukov--Vafa--Witten superpotential
\cite{Gukov:1999ya,Becker:2006ks}
\begin{equation}
	W(t,\tau)=\int G_3(\tau) \wedge\Omega(t),
	\label{eq:GVW-geometric}
\end{equation}
with $G_3(\tau)=(F_3-\tau H_3)$\,, $\tau=C_0+i/g_s$. The form $\Omega(t)$ is the nowhere-vanishing holomorphic three-form of the Calabi--Yau threefold, with $t$ denoting the complex-structure moduli. In particular, supersymmetric Minkowski vacua satisfy
\begin{equation}
	W=0,\qquad \partial_AW=0.
	\label{eq:susy-mink-geometric}
\end{equation}
These conditions are equivalent to requiring $G_3 \in H^{2,1}$ at the vacuum.
Notice that, since the tree-level flux superpotential is independent of the K\"ahler moduli, these conditions leave them unfixed \cite{Kachru:2003aw,Denef:2004dm,Denef:2005mm,Giryavets:2003vd}.
If we want to look for fully stabilized $\mathcal N=1$ Minkowski vacua, it would thus be tempting to choose a Calabi--Yau threefold with $h^{1,1}=0$, starting directly without such moduli. But no smooth compact Calabi--Yau threefold can have this property, because its K\"ahler form represents a nonzero class in $H^{1,1}$. However, mirror symmetry exchanges $h^{1,1}$ and $h^{2,1}$ \cite{Strominger:1996it}, and Calabi--Yau threefolds with $h^{2,1}=0$ do exist and are called rigid \cite{Logan_2018}. Thus mirror symmetry suggests that we might be able to formulate string theory on these `non-geometric' string backgrounds with $h^{1,1}=0$ \cite{Candelas:1993nd}. 

To identify the ingredients of such a formulation, notice that in the geometric case \eqref{eq:GVW-geometric} can be written as
\begin{equation}
W(t,\tau)=\sum_{n=1}^{b_3}\bigl(N^{n}-\tau M^{n}\bigr)\,\Pi_{n}(t)\,,
\qquad \Pi_n(t)\equiv\int_{\gamma_n}\Omega\,,
\label{eq:bw-W}
\end{equation}
where $\gamma_{n}$ is an integral basis of $H_3(X,\mathbb{Z})$ and $F_3 = \sum_n N^n [\gamma_n]$, $H_3 =\sum_{n} M^n [\gamma_n]$, where $[\gamma_n]$ are the Poincaré duals of $\gamma_n$,  and  $N^n$, $M^n$ $\in \mathbb{Z}$ 
by flux quantization. In addition, the total  D3-brane charge provided by the fluxes reads in this notation
\begin{equation}
N_{\rm flux}=\int_XF_3\wedge H_3=\sum_{n,m}N^n\,I_{nm}\,M^m\;,
\label{eq:bw-charge}
\end{equation}
where $I_{nm}=\int_X[\gamma_n]\wedge[\gamma_m]$ is the so-called \emph{intersection matrix}. 

The geometric notions above are special cases of notions expected to exist in any $\cN=(2,2)$, $c=9$ superconformal worldsheet theory with integral $U(1)$ R-charges \cite{Boucher:1986bh, Gepner:1987qi, Banks:1987cy} that admits suitable D-branes. In this setting, $H_3(X,\mathbb{Z})$ is replaced by a lattice of charges of A-branes (boundary states preserving the A-type combination of left- and right-moving supercharges, the counterparts of special Lagrangian cycles \cite{Ooguri:1996ck}), and the intersection form on this lattice by the open-string Witten index between pairs of A-branes \cite{Brunner:1999jq,Cecotti:1991me}. Likewise, $H^\ast(X,\mathbb C)=\bigoplus_{p,q}H^{p,q}(X)$ is replaced by the space of Ramond--Ramond (RR) ground states \cite{Lerche:1989uy} and the Hodge type $(p,q)$ of each ground state is determined by its left and right $U(1)$ R-charges. The ground states that couple to A-branes span the analogue of $H^3(X,\mathbb{C})$ and the role of the holomorphic three-form $\Omega$ is played by the RR ground state of Hodge type $(3,0)$, obtained by spectral flow from the Neveu--Schwarz (NS) vacuum \cite{Schwimmer:1986mf}. Concretely, the charge of an A-brane $\gamma$ is the vector of overlaps of its boundary state with the RR ground states $|\ell \rangle$ that couple to A-branes: $\langle \gamma|\ell\rangle$. The period of $\gamma$ is then the component of this vector along $\Omega$,
 \be \label{eq:periods_def}
  \Pi_\gamma=\langle \gamma|\Omega\rangle\,,
 \ee
that is, the disk one-point function of the RR ground state $\Omega$ with boundary condition $\gamma$. Given this data, three-form fluxes generate a superpotential of the form \eqref{eq:bw-W} \cite{Becker:2006ks}. In the geometric case, a D5-brane (NS5-brane) wrapping $\gamma \in H_3(X,\mathbb{Z})$ is a domain wall in four dimensions across which $F_3$ ($H_3$) jumps by one unit along $[\gamma]$, and its BPS tension is fixed by the jump of $W$ \cite{Gukov:1999ya}. The same argument applies when $\gamma$ is replaced by an A-brane and the tension is computed via the periods. Fluxes are therefore labelled by integer vectors $N^n$, $M^n$ with respect to a basis $\gamma_n$ of the A-brane charge lattice, the superpotential is again \eqref{eq:bw-W} with $\Pi_n=\langle\gamma_n|\Omega\rangle$, and the flux contribution to the D3-brane charge is \eqref{eq:bw-charge} with $I_{nm}$ being the open-string Witten index. Equivalently, the flux $G_3 = F_3 -\tau H_3$ can be expanded, with coefficients $A^\ell$, in a complex basis dual to the RR ground states that couple to A-branes. The advantage of this complex basis is that its elements have definite Hodge type. As a result, in the complex basis the supersymmetry conditions \eqref{eq:susy-mink-geometric} are imposed simply by keeping only the coefficients of type $(2,1)$, while the integral basis is needed to impose flux quantization. Finally, the D3-brane charge of the fluxes and of any D3-branes must cancel that of the orientifold plane, $N_{\rm flux}+N_{\rm D3} = Q_{\rm O3}$\,.

The discussion above tells us what we need to compute from the worldsheet, but not how. The internal worldsheet theory is a strongly interacting two-dimensional superconformal field theory, and finding its boundary conditions and evaluating the amplitudes directly as a function of the moduli is in general a hard problem. A way around this is to realize it as the infrared fixed point of a Landau--Ginzburg (LG) model \cite{Martinec:1988zu, Vafa:1988uu, Greene:1988ut, Witten:1993yc, Witten:1993jg}, a two-dimensional theory of chiral superfields whose interactions are encoded in a polynomial worldsheet superpotential $\cW$, orbifolded by the symmetry that makes the $U(1)$ R-charges integral \cite{Vafa:1989xc, Intriligator:1990ua}. Since $\cW$ is not renormalized along the flow, the quantities entering the dictionary described above are protected and can be computed directly in the LG model \cite{Becker:2006ks, Chen:2025rkb}. In such a model the A-branes are integration contours in field space, the periods are integrals of $e^{-\cW}$ over them, the Witten index is the intersection number of the contours, and the moduli from the untwisted sector of the orbifold are coefficients of the marginal deformations of $\cW$ \cite{Lerche:1989uy, HoriIqbalVafa}. 
This approach was first applied to the $(x^3)^{\otimes 9}$ and $(x^4)^{\otimes 6}$ models \cite{Becker:2006ks}, which have no K\"ahler moduli. In the $(x^3)^{\otimes 9}$ model, whose orientifold has $63$ complex-structure moduli and an O-plane charge of only $12$, no vacuum with all moduli stabilized was found within the tadpole bound \cite{Becker:2022hse, Becker:2023rqi, Becker:2024ijy}. In the $(x^4)^{\otimes 6}$ model such vacua were reported \cite{Rajaguru:2024emw, Becker:2024ayh}, but they relied on an O-plane charge of $40$, and it was later found in \cite{Morros:2026yyi} that the correct charge is $20$, so that these solutions exceed the tadpole bound. Symmetry-based arguments for the existence of isolated vacua in these models were given in \cite{Chen:2025rkb}; see also \cite{Mohseni:2025tig,Castellano:2026wtv,Mohseni:2026ueo,Baykara:2026jzs}. The O-plane charges of other Gepner models \cite{Gepner:1987vz,Gepner:1987qi} without K\"ahler moduli were computed in \cite{Morros:2026yyi} and it was found that an orientifold of the $(x^3)^{\otimes 3} \otimes (x^6)^{\otimes 3}$ model has charge $36$, the largest among them, for only $83$ untwisted complex-structure moduli\footnote{This model also has one modulus in a twisted sector of the orbifold. In \cite{Morros:2026yyi} it was taken to be removed by the orientifold projection. We show in Appendix~\ref{app:parity} that it survives, and we only keep fluxes that make it massive (see Sec.~\ref{sec:pot}).}. This makes it a natural setting to look for fully stabilized vacua, and it is the model we study here. 

In Sec.~\ref{sec:pot} we introduce the orbifold of the $(x^3)^{\otimes 3} \otimes (x^6)^{\otimes 3}$ LG model we analyze in this work, and we explicitly compute all the data we need to search for ${\mathcal N}=1$ Minkowski vacua. In Sec.~\ref{sec:search} we then search for integer fluxes that solve the vacuum conditions and give a mass to as many fields as possible. The space of quantized fluxes is discrete and combinatorially vast \cite{Denef_2004}, and a direct search over the integers is computationally prohibitive. Instead, we use gradient-based optimization methods in which the fluxes are treated as continuous variables and quantized solutions are recovered at the end. To do so, we encode all the conditions we want to impose, namely flux quantization, the desired D3-brane charge of the fluxes and a large number of massive fields, in a single \emph{loss function} of the continuous variables, which is small when the conditions are satisfied, and whose gradient indicates at every step in which direction to move. The gradients are computed by automatic differentiation~\cite{Baydin:2018AD}, the technique underlying the training of neural networks, and to minimize the loss we use both standard machine learning optimizers, such as Adam~\cite{Kingma:2015Adam}, and more recent physics-inspired optimizers (Energy Conserving Descent~\cite{DeLuca:2022ECD,DeLuca:2023ECD}), whose energy-conserving dynamics prevents the search from stopping at local minima where only some of the conditions hold. Every solution recovered in this way is then checked independently, and also used as a starting point for a random walk on the integer lattice, which uncovers many more. Using this approach, we find more than two million inequivalent vacua in which all moduli are massive at $N_{\rm flux}=36$, namely isolated $\mathcal N=1$ Minkowski vacua with no moduli and no D3-branes. We also find vacua with up to $82$ massive fields at $N_{\rm flux}=22$.
We share the vacua in the public repository \href{https://github.com/gbdl/isolated-minkowski}{github.com/gbdl/isolated-minkowski}.
Both sets of vacua violate the Refined Tadpole Conjecture \cite{Bena:2020xrh, Bena:2021wyr,Bena:2021qty,Plauschinn:2021hkp,Lust:2021xds,Marchesano:2021gyv,Grana:2022dfw,Tsagkaris:2022apo,Coudarchet:2023mmm,Braun:2023pzd,Braun:2020jrx,Braun:2023edp}, which in our normalization\footnote{We define $N_{\rm flux}$ in the covering space, as in \cite{Becker:2006ks}, which accounts for the factor of $2$ relative to \cite{Bena:2020xrh}.} reads $N_{\rm flux}>\tfrac{2}{3}\,n_{\rm stab}$: the former by a factor of about $1.6$ and the latter by a factor of about $2.5$. 

To conclude, let us summarize what is assumed in this work. We take the light fields to be described by a four-dimensional $\mathcal N=1$ effective theory whose K\"ahler metric is non-degenerate at the vacuum. The existence of the vacua and the number of massive fields then follow from $W$ alone, which is protected \cite{Becker:2006ks, Chen:2025rkb}. These vacua lie in the interior of moduli space, that is, the axio-dilaton is fixed at  $\tau=e^{\pi i/3}$, where $g_s=2/\sqrt3$, and the complex-structure moduli sit at the Fermat point, so there is no weak-coupling or large-volume limit to appeal to \cite{Lust:2022mhk}. With these assumptions, we find more than two million inequivalent isolated $\mathcal{N} = 1$ Minkowski vacua using an efficient, but not exhaustive, search method, and we expect many more to exist \cite{toappear}.

\section{Flux Superpotential}\label{sec:pot}
The $(x^3)^{\otimes 3} \otimes (x^6)^{\otimes 3}$ LG model is characterised by the holomorphic worldsheet superpotential 
 \begin{equation}
 \mathcal W_0=\sum_{i=1}^{3}x_i^3+\sum_{a=4}^{6}x_a^6+z^2,
 \label{eq:model}
\end{equation}
where $x_1,\dots,x_6$ and $z$ are the scalar components of the chiral superfields. The superpotential is quasi-homogeneous, and the model flows to a superconformal theory with $c=3 \sum_{i=1}^6 (1-2/d_i)=9$, where $d_i$ is the degree of $x_i$ in $\mathcal{W}_0$. A string vacuum requires the GSO projection, which on the internal theory projects onto integral $U(1)$ R-charges in the Neveu--Schwarz sector \cite{Gepner:1987qi, Banks:1987cy}. This is implemented by gauging the $\bZ_6$ symmetry generated by $g=e^{2\pi\ii J_0}$, with $J_0$ the zero
mode of the R-current. Its action on the fields is as below
\begin{equation}
  g:\ (x_{1,2,3},\,x_{4,5,6},\,z)\ \mapsto\ (\omega^2x_{1,2,3},\ \omega\,x_{4,5,6},\ -z),\qquad \omega\equiv e^{\pi\ii/3}.
  \label{eq:orbifold}
\end{equation}
The quadratic factor $z^2$ does not contribute to $c$, but ensures, through its transformation under $g$, that the same orbifold also implements the projection correctly in the Ramond sector\footnote{Without the $z^2$ factor, $g$ acts as $-1$ on $dx_1\wedge\dots\wedge dx_6$, and the orbifold action in the Ramond sector would have to be dressed with an additional sign.}. 

Since the model has no marginal $(a,c)$ deformations, and hence no K\"ahler moduli \cite{Vafa:1989xc}, its moduli arise only from the marginal $(c,c)$ deformations. In geometric Calabi--Yau compactifications, these deformations correspond to classes in $H^{2,1}$, and their parameters are complex-structure moduli. We retain this terminology in the present non-geometric setting. We set $\bd\equiv(d_1,\dots,d_6)=(3,3,3,6,6,6)$. The untwisted marginal $(c,c)$ deformations are represented by the $83$ monomials $\mathbf x^{\bk}=\prod_{i=1}^6 x_i^{k_i}$ with $0\leq k_i\leq d_i-2$ and $\sum_i k_i/d_i=1$. These form a basis of the charge-one subspace of the Jacobian ring of $\mathcal W_0$ \cite{Lerche:1989uy}.  Denoting this set of exponents by $\mathcal M$, we write the deformed worldsheet superpotential as
\begin{equation}
 \mathcal W(\mathbf x,z;t)=\mathcal W_0+
 \sum_{\bk\in\mathcal M}t^{\bk}\mathbf x^{\bk}.
 \label{eq:deformation}
\end{equation}
The orbifold also has one $g^3$-twisted marginal operator. We consider the orientifold of \cite{Morros:2026yyi}, with parity $\mathcal P=\Omega_B\sigma$ whose action on LG fields is
\begin{equation}
 \sigma:(x_{1,2,3},x_{4,5,6},z)
 \mapsto(e^{\pi i/3}x_{1,2,3},e^{\pi i/6}x_{4,5,6},iz).
 \label{eq:parity}
\end{equation}
Here $\Omega_B$ denotes B-type worldsheet parity \cite{Brunner:2004, Hori:2006ic}, and
$\sigma^2=g$. The 83 polynomial
deformations survive this projection, and so does the twisted modulus, as we show in Appendix~\ref{app:parity}. Together with $\tau$, the closed-string sector then contains $85$ complex
fields and no K\"ahler moduli. As explained at the end of this section, our results do not depend on the fate of the twisted modulus. In the covering-space normalization used here,
the orientifold contributes $-36$ units of D3 charge, that is $Q_{\rm O3}=36$, so
\begin{equation}
 N_{\rm flux}=\frac{\int G_3\wedge\overline G_3}{\tau-\bar\tau}
 =\int F_3\wedge H_3=36-N_{\rm D3}.
 \label{eq:tadpole}
\end{equation}
We target $N_{\rm flux}=36$, requiring no additional D3-branes.

The periods and integral charge pairing are obtained from
A-branes~\cite{HoriIqbalVafa,Becker:2006ks}.
For a degree-$d$ factor, the elementary contour $V_n$ runs inward
along the ray of angle $2\pi(n+1)/d$ and outward along that of angle
$2\pi n/d$. These contours satisfy $\sum_nV_n=0$. Their RR overlaps
and open-string Witten indices are
\begin{equation}
 \begin{aligned}
 \langle V_n|\ell\rangle
 &=\int_{V_n}x^{\ell-1}e^{-x^d}\,dx
 =\frac{\zeta_d^{n\ell}(1-\zeta_d^\ell)}{d}
   \Gamma\!\left(\frac\ell d\right),\\
 I_d(n',n)&=\delta^{(d)}_{n,n'}-\delta^{(d)}_{n,n'+1},
 \qquad \zeta_d=e^{2\pi i/d}.
 \end{aligned}
 \label{eq:localdata}
\end{equation}
Here $1\leq\ell\leq d-1$, and $\delta^{(d)}$ tests equality modulo $d$.
Spectral flow relates the RR label $\ell$ to the chiral monomial
$x^{\ell-1}$. Suppressing the quadratic contour, the regular orbifold
cycles and their intersections are
\begin{equation}
 \begin{aligned}
 \gamma_{\bn}&=\frac1{\sqrt6}\sum_{r=0}^{5}(-1)^r
 V_{\bn+r\bOne},\qquad V_{\bn}=\bigotimes_{i=1}^{6}V_{n_i},\\
 I_{\bn'\bn}&=\sum_{r=0}^{5}(-1)^r
 \prod_{i=1}^{6}I_{d_i}(n_i'+r,n_i).
 \end{aligned}
 \label{eq:orbifolddata}
\end{equation}
The sign comes from $z^2$. The regular charge space has rank 168.
A selected integral wedge basis has pairing $I_{168}$ with determinant
four; it is not a unimodular basis of the full covering-theory lattice.
Resolving two branes fixed by $g^3$ supplies the additional twisted
charges~\cite{Brunner:2004} and gives
\begin{equation}
 \begin{aligned}
 I_{170}&=\begin{pmatrix}I_{168}&I_{168}U/2\\
 -(I_{168}U/2)^T&J\end{pmatrix},\\
J&=\begin{pmatrix}0&-1\\1&0\end{pmatrix},\qquad \det I_{170}=1.
 \end{aligned}
 \label{eq:fullpairing}
\end{equation}
The columns of $U$ are the wedge-basis coordinates of the parents
$U_a=\sum_{n_4,n_5,n_6=0}^{2}\gamma_{(0,0,a,n_4,n_5,n_6)}$,
with $a=0,1$. They obey $U^TI_{168}U=2J$, and $I_{168}U$ is even
entrywise.
For the purely untwisted fluxes considered below, integer coefficients
in the regular wedge basis give quantized charges in this full lattice.
This must be distinguished from imposing integer periods only on a
non-unimodular sublattice. The pairing \eqref{eq:fullpairing} also includes the two twisted charges, so it gives the quantization condition and the D3-brane charge for fluxes along them as well. Turning on such twisted fluxes additionally requires the periods of the resolved branes, which we leave for future work.

Define $a_i=6/d_i$, $S_{\bl,i}=a_i\ell_i$, $D=\prod_i d_i=3^3 6^3$, and
\begin{equation}
 P(\bl)=\prod_{i=1}^{6}(1-\omega^{S_{\bl,i}})
 \Gamma\!\left(\frac{\ell_i}{d_i}\right).
 \label{eq:periodproduct}
\end{equation}
The allowed untwisted RR labels satisfy $1\leq\ell_i<d_i$ and
$\sum_i a_i\ell_i\equiv3\pmod6$. Their Hodge types
$(3,0),(2,1),(1,2),(0,3)$ correspond to weighted sums
$9,15,21,27$, respectively. The tensor-product overlaps give
\begin{equation}
 \langle\gamma_{\bn}|\bl\rangle
 =\frac{\sqrt6}{D}\,\omega^{\bn\cdot\bS_{\bl}}P(\bl).
 \label{eq:periods}
\end{equation}
The RR ground state $\Omega$ entering \eqref{eq:periods_def} is $|\bOne\rangle$. Writing the Poincar\'e-dual regular charges with the same symbols,
integer fluxes therefore give the superpotential \eqref{eq:bw-W} with $\Pi_{\bn}(t)=\langle\gamma_{\bn}|\bOne\rangle_t$, the overlap evaluated with the deformed superpotential \eqref{eq:deformation}. The coefficients $N^{\bn},M^{\bn}\in\mathbb Z$ are redundant when all
regular generators are retained. In an independent wedge basis,
$N_{\rm flux}=N^TI_{168}M$.

For the search it is convenient to use the complex basis introduced in Sec.~\ref{sec:1}. At the vacuum value $\tau_0$ of the axio-dilaton we expand
$G_3(\tau_0)=\sum_{\bl}A^{\bl}\Omega_{\bl}$ in the Fourier basis
$\Omega_{\bl}=\sqrt6\,D^{-1}\sum_{[\bn]}
\omega^{\bn\cdot\bS_{\bl}}\gamma_{\bn}$, where $[\bn]$ runs over
phase-label orbits. In these conventions
$\overline{\Omega_{\bl}}=\Omega_{\bd-\bl}$.
Set $t^0=\tau-\tau_0$, $\Delta\tau=\tau_0-\bar\tau_0$, and
$L_i=1+\sum_{\alpha=1}^{r}k_{\alpha i}$. The explicit local
superpotential is~\cite{Becker:2022hse}
\begin{equation}
 \begin{aligned}
 W={}&\frac1D\sum_{\bl}\sum_{r=0}^{\infty}\frac{(-1)^r}{r!}
 \sum_{\bk_1,\ldots,\bk_r\in\mathcal M}\\
 &\quad\times\left(\prod_{\alpha=1}^{r}t^{\bk_\alpha}\right)
 P(\bL)\,\mathcal C_{\bl,\bL}(t^0),\\
 \mathcal C_{\bl,\bL}(t^0)={}&
 A^{\bl}\left(1+\frac{t^0}{\Delta\tau}\right)
 \delta_{\bS_{\bL}+\bS_{\bl}}\\
 &-\overline{A^{\bl}}\frac{t^0}{\Delta\tau}
 \delta_{\bS_{\bL}-\bS_{\bl}}.
 \end{aligned}
 \label{eq:explicitW}
\end{equation}
Here $\delta_{\mathbf v}=1$ if every component is zero modulo six,
and vanishes otherwise; the arguments of the Gamma functions in $P(\bL)$ are not reduced modulo $d_i$. The factor $(-1)^r$ follows from Eq.~\eqref{eq:deformation}.
The conjugated coefficients enforce the reality of $F_3,H_3$ as $\tau$
varies. This expansion includes all Taylor orders in the untwisted
deformations and is exactly linear in $\tau$.

The expansion \eqref{eq:explicitW} does not involve the $g^3$-twisted modulus, which we denote by $T$ which survives the projection (Appendix~\ref{app:parity}). The generator of the quantum $\bZ_6$ symmetry of the orbifold acts by $-1$ on the $g^3$-twisted sector and trivially on the untwisted sector, so for untwisted fluxes $W$ is even in $T$. At $T=0$ the vacuum conditions are therefore unchanged, and the Hessian splits into the $84 \times 84$ block obtained from \eqref{eq:explicitW} and the single entry $\partial_T^2W$. The second derivatives of $W$ are governed by the Yukawa couplings: for $G_3\in H^{2,1}$ and two complex-structure moduli labelled by $\mu$, $\nu$ one has $\partial_\mu\partial_\nu W\propto\sum_{\bk}C_{\mu\nu\bk}\,A^{\bk+\bOne}$, where $C_{\mu\nu\bk}=\langle\phi_\mu\,\phi_\nu\,\mathbf x^{\bk}\rangle$ is the three-point function of the chiral primaries $\phi_\mu$, $\phi_\nu$ that generate the corresponding marginal deformations. For the untwisted moduli this is the content of the quadratic terms in \eqref{eq:explicitW}, with the Kronecker delta enforcing the selection rule. For the twisted modulus we need the couplings $C_{TT\bk}=\langle T\,T\,\mathbf x^{\bk}\rangle$. Each minimal-model factor has its own conserved $U(1)$ R-charge, and a three-point function of chiral primaries vanishes unless the charges in factor $i$ add up to $1-2/d_i$. Since $T$ carries charges $(0,0,0,\tfrac13,\tfrac13,\tfrac13)$, the coupling $C_{TT\bk}$ can be nonzero only for $\mathbf x^{\bk}=x_1x_2x_3$, where it does not vanish because $x_1x_2x_3$ maps the $g^3$-twisted state of charge $(1,1)$ to the one of charge $(2,2)$ and the topological two-point function pairs these two states. Hence $\partial_T^2W\propto A^{\bl_\ast}$ with $\bl_\ast=(2,2,2,1,1,1)$, and $T$ is massive if and only if $A^{\bl_\ast}\neq0$. In Sec.~\ref{sec:search} we only keep vacua with $A^{\bl_\ast}\neq0$, so that those that have a full-rank $84 \times 84$ Hessian block are isolated, with all $85$ fields massive. We stress that our vacua are isolated in either case. If $T$ is present, as we find in  Appendix~\ref{app:parity}, the condition $A^{\bl_\ast}\neq0$ makes it massive; if it is projected out as assumed in \cite{Morros:2026yyi}, the full-rank $84\times84$ block already accounts for all fields. 

The vacua we study sit at an enhanced discrete symmetry point. At
this point we have the phase rotations $\bZ_3^3\times\bZ_6^3$ of the
LG fields and a $\bZ_6\subset SL(2,\bZ)$ that acts on $G_3$ by a phase at $\tau_0$ \cite{Mohseni:2025tig}. For the $(x^3)^{\otimes 9}$ and $(x^4)^{\otimes 6}$
LG orbifolds it was argued in \cite{Chen:2025rkb} that the existence of
critical points of $W$ at such a point is robust. We expect a similar
argument to apply here. 
\section{Optimization, Results}\label{sec:search}
In practice, we start with all untwisted fluxes of type $(2,1)$ turned on in the Fourier basis with arbitrary complex coefficients. Then using \eqref{eq:fullpairing}, \eqref{eq:periods}, and
\begin{equation}
   G_3 = \sum_{\bl} A^{\bl} \Omega_{\bl} = \sum_{\bn} (N^{\bn}-\tau M^{\bn}) \gamma_{\bn} 
\end{equation}
we are able to translate the constraint that $N^{\bn},M^{\bn}\in \bZ$ into a set of linear constraints on the $A^{\bl}$'s. The tadpole contribution of the fluxes in \eqref{eq:tadpole} can then be computed in terms of the $A^{\bl}$'s using \eqref{eq:fullpairing}. For $\Omega_{\bl}\in H^{2,1}$, the first non-zero terms in \eqref{eq:explicitW} are quadratic in the moduli and linear in the $A^{\bl}$'s. For convenience let us write each $A^{\bl}= a^{\bl}_r+\rmi a^{\bl}_i$ where $a^{\bl}_r, a^{\bl}_i \in \mathbb{R}$\,. Then the integrality constraint, tadpole contribution of fluxes and rank of the Hessian of the flux superpotential can be summarized as follows:
\begin{equation} 
    X =  \texttt{M}\cdot a,\qquad
    Y = a^T\cdot\texttt{Q}\cdot a,\qquad
    R = \textrm{rank}(\texttt{H}\cdot a)
\end{equation}
where in our model:
\[
 a\in\mathbb{R}^{166}\,,\quad
 \texttt{M}\in\mathbb{R}^{336\times166},\quad
 \texttt{Q}\in\mathbb{R}^{166\times166},\quad
 \texttt{H}\in\mathbb{C}^{84\times84\times166}.
\]

With this parametrization, the two physical questions we set out to study in this work are as follows.
After imposing quantization, i.e.,~ $X\in \bZ^{336}$,
\begin{enumerate}
    \item What is the set of allowed pairs $(R,Y)$ with $Y\leqslant 36$? This tells us how many moduli can be stabilized with a given tadpole contribution.
    \item Are there isolated solutions with $Y = 36$? I.e.~isolated Minkowski vacua with no moduli and no branes?  
\end{enumerate}
Before proceeding, notice that in this parametrization we have to search for $a \in \mathbb{R}^{166}$ such that $336$ linear combinations of its components are integer.  To simplify the search, we can first parametrize the problem such that flux quantization is automatic. First, factorize $\texttt{M} = K S$, where $K$ is an integer rectangular matrix and $S$ is a positive diagonal matrix. Defining $b\equiv Sa$, flux quantization amounts to requiring that $Kb\in\mathbb Z^{336}$. By finding an invertible square matrix $B$ and two integer matrices $C,D$, such that $B = D K$ and $K = CB$, we get that
\begin{equation}
    X \in \mathbb{Z}^{336} \quad\Longleftrightarrow\quad
b=B^{-1}z\,\quad\hbox{for some }z\in\mathbb{Z}^{166}.\end{equation}
In other words, flux quantization is now automatic if we search in the space of $z 
\in\mathbb{Z}^{166}$; in this basis, the charge reads \footnote{In this construction, we use the freedom in choosing $B$ to minimize the absolute values of the elements of the $Q$ matrix, in order to explore the region $Y\leqslant 36$ without relying on large $z$ values.}
\begin{equation}\label{eq:chargeQ}
    Y = z^T Q z,\qquad
    Q = (BS)^{-T}\texttt{Q}(BS)^{-1}.
\end{equation}
With this rewriting, flux quantization no longer needs to be imposed as a separate condition, but the integer space we have to search is still combinatorially very large. To explore it more efficiently, we use a relaxation method: we search over a continuous variable $v \in \mathbb{R}^{166}$ and steer the search towards integer values. This allows us to use gradient-based methods. To do so we engineer \emph{loss functions}, i.e.~non-negative functions of the search variables that are small when the physical conditions are satisfied, so that following their negative gradients can guide the search towards the regions of the search space we are interested in. In addition to the charge \eqref{eq:chargeQ}, the other quantity we need is the rank $R$ of the matrix $A\equiv\texttt{H}\cdot a$. The rank is a discontinuous, non-differentiable function of $a$, so for a gradient-based search we replace it with the following smooth approximation. Let $\sigma_i$ be the singular values of $A(a)$ and define $s_i^2 \equiv \frac{\sigma_i^2}{\sum_k \sigma_k^2}$. For $A(a)\neq0$ and $\xi>0$, we define
\begin{equation}
    s_\xi(a) \equiv \sum_{i} \frac{s_i^2}{s_i^2 + \xi^2}\;.
\end{equation}
Each term in the sum is a smoothed version of the step function that counts one singular direction, with $\xi$ setting the scale at which a normalized singular value is counted, and $\lim_{\xi\to0^+}s_\xi(a)=\operatorname{rank}A(a)$. 
At finite $\xi$, this differentiable proxy remains below the actual rank and need not be an integer. Maximizing it encourages more singular directions to acquire appreciable weight, while the actual rank is evaluated independently once an integer flux configuration has been recovered.

The gradients of the resulting loss functions, which we describe in detail for each search in the next subsections, can be evaluated efficiently using \emph{automatic differentiation}, or \emph{autodiff}\footnote{A program evaluating the loss is composed of elementary operations with known derivatives; autodiff combines them through the chain rule, yielding derivatives of the output that are exact up to floating-point accuracy.}. Backpropagation in neural networks is an application of this algorithm, and its efficiency is a key ingredient in making modern deep learning practical~\cite{Baydin:2018AD}. Here we apply the same methods directly to the relaxed flux variables and to the loss functions defined below.

Our task is then to \emph{minimize} the loss. Since the loss combines several objectives at once, namely flux quantization, the target charge and a large rank, its landscape can have a very rich geometry. In particular, it can have high local minima, where some conditions are satisfied but others are violated. Given the gradients, we then have to choose a dynamics that, starting from random initial values of the search variables, repeatedly updates them according to a prescribed rule. A widely used choice is Adam~\cite{Kingma:2015Adam}, which keeps exponentially weighted averages of the gradient and of its componentwise square and uses them to adapt the size of the update in each coordinate; it is the first of the two optimizers we use. A limitation especially relevant to our problem is that Adam, like other gradient descent methods, can get stuck in a local minimum with a high value of the loss. Physically, these algorithms implement friction-dominated motion in the loss landscape, which can stop at high local minima. In machine learning, the randomness coming from evaluating the gradient on minibatches of data can help such methods escape local minima~\cite{Kleinberg:2018Escape}. In our search there are no data to sample from and no natural source of stochastic gradients, so when using Adam we repeat the search from many random initializations to explore different basins. This motivates the choice of a second family of optimizers, \emph{Energy Conserving Descent} (ECD)~\cite{DeLuca:2022ECD,DeLuca:2023ECD, DeLuca:2025Inference}, specifically the ECD$_{q=1}$ algorithm introduced in Ref.~\cite{DeLuca:2025Inference}. ECD algorithms seek global minima by following an energy-conserving (Hamiltonian) dynamics on the loss landscape. Thanks to energy conservation, they cannot stop at high local minima, allowing even a single trajectory to continue exploring the full landscape.  In this paper, we run both Adam and ECD on the same continuous objectives from many random initial conditions, and then recover integer candidates from the trajectories and check their charge and rank independently. In our exploration, we found that they recover different kinds of solutions, but we did not perform a systematic comparison of the different optimization methods, which we leave to future work \cite{toappear}.
\subsection{First search: the tadpole bound}\label{sec:unconstr}
We design a differentiable loss function whose terms encourage high rank, flux quantization, and the desired charge. To impose a fixed charge $Y = y$, we start from \eqref{eq:chargeQ}, we consider the relaxed variable $v$, and we further change basis to make the product euclidean. All in all, we define  $Q \equiv G^T G$ and $u \equiv y^{-1/2}Gv $, such that fixed charge is imposed as $|u|^2 = 1$. 
We then consider the loss function
\begin{equation}
\begin{aligned}
&\mathcal{L}(u;y,\xi,\lambda_1,\lambda_2)
 \equiv \left(1-\frac{s_\xi(a(u))}{84}\right)\\
&\qquad +\frac{\lambda_1}{166}
 \sum_{j=1}^{166}\sin^2(\pi v_j(u))
 +\lambda_2\left(u^T u-1\right)^2\;,
\end{aligned}
\end{equation}
which we minimize over $u$ while keeping $y$ fixed, and empirically adjusting the hyperparameters $(\xi,\lambda_1,\lambda_2)$. As discussed above, $\xi$ controls the smoothness of our approximation for the rank, while $\lambda_1,\lambda_2$ are relative weights of the different terms in the loss, which can be tuned to steer the optimization in case one objective is harder than the other.
At the end of the optimization trajectory, we have a candidate $u$ for which the loss is small so that the conditions are very close to be simultaneously satisfied. Then we round $v(u)$ to the closest integer, and compute the corresponding charge and rank, which we record. In addition to the final point of the optimizer trajectory, we also keep track of $\sin^2(\pi v_j(u))$ during the optimization independently. Any time we visit a point where this quantity is small we round it and check its charge and rank, and record it if the extracted charge at or below the tadpole bound. For rounding, we used coordinate rounding, Babai nearest-plane decoding and similar alternatives. In this search, we targeted all $y = 8,\dots,23$. Notice that this is not the maximum $Y$ we can access, since the exploration and the rounding can result in $Y\neq y$. We only kept all the ones for which $Y\leqslant 36$. 

The combined search produced 63,701 unique vacua, distributed as displayed in Fig.~\ref{fig:RvsY}.
Numerical settings are given in Appendix~\ref{app:numdetails-1}.
\begin{figure}[!ht]
    \centering
    \includegraphics[width=1.0\linewidth]{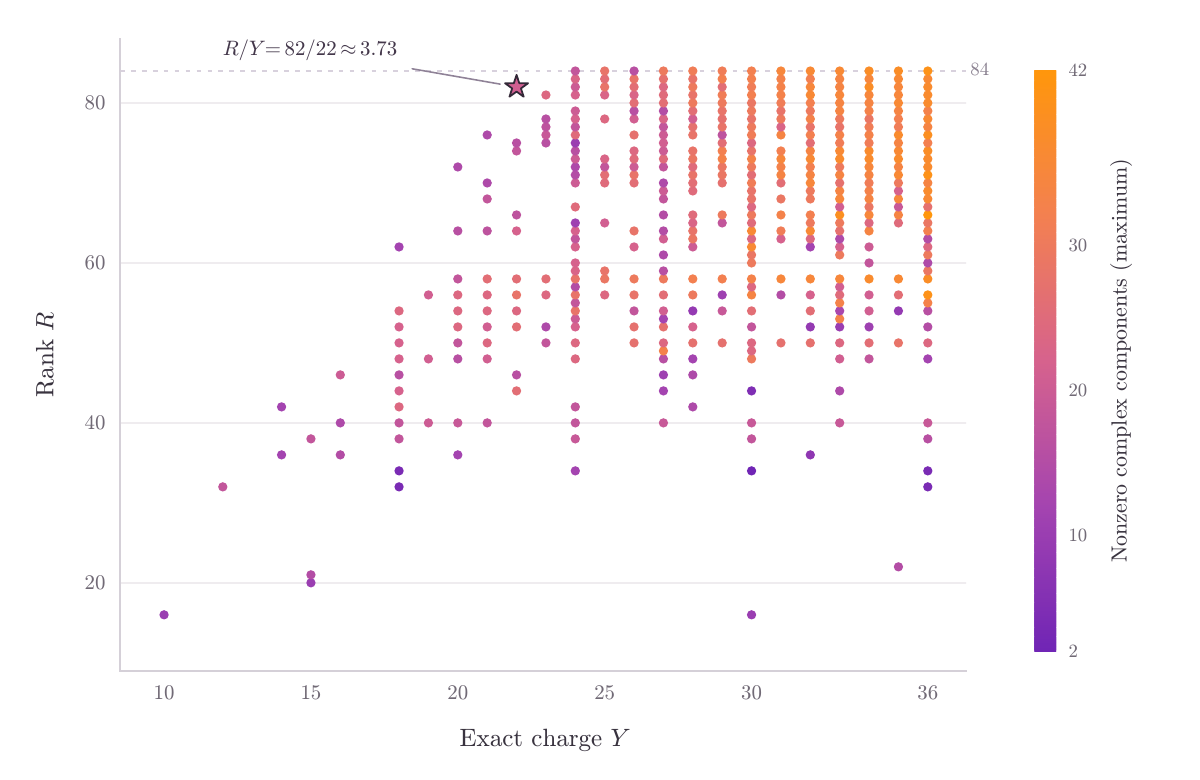}
    \caption{Vacua obtained via a gradient-based search, using a loss function that encourages large rank, correct tadpole, and flux quantization. 
    Continuous-flux points found during the search are rounded to integers as described in the main text, resulting in the solutions displayed here. The color coding describes the number of non-zero complex components of the corresponding $a$ vector.
    Different vacua can realize the same $(R,Y)$ pair, and we colored the corresponding point with the color of the maximum number of non-zero $a$ components realized.    The largest $R/Y$ ratio that emerged in this search is $82/22 \approx 3.73$.}
    \label{fig:RvsY}
\end{figure}
In our normalization the Refined Tadpole Conjecture requires $n_{\rm stab}<\tfrac32\,N_{\rm flux}$. Since $R$ counts only massive fields, every vacuum in Fig.~\ref{fig:RvsY} with $R>\tfrac32\,Y$ violates it. The largest ratio we find, $R/Y=82/22\approx3.73$, exceeds the bound by a factor of about $2.5$.
\subsection{Second search: Isolated vacua}\label{sec:constr-flux}
The search described in Sec.~\ref{sec:unconstr} uncovered many quantized vacua, with different charges and fluxes turned on. Of particular interest are full rank solutions where one of $a_{165}$ and $a_{166}$ are not zero, as these correspond to vacua with all moduli stabilized. The unconstrained search in Sec.~\ref{sec:unconstr} happens to have found 258 such vacua, of which 247 not related by $a \to - a$. In Sec.~\ref{sec:continuous-restricted} we describe a further gradient-based search targeting specifically this class of solutions, and in Sec.~\ref{sec:integer-local} we describe a method to explore the existence of known solutions locally close to an existing one.

\subsubsection{Continuous approach}\label{sec:continuous-restricted}
To target solutions with a non-zero $a_{165}$ or $a_{166}$, we parametrize the integer variable $z$ as $z = (x, c_1,c_2)$ with $x \in \mathbb{Z}^{164}$, and we notice that
\begin{equation}
    a_{165} = \frac{4 c_1 - 2 c_2}{36 S_{165}}\;,\qquad a_{166} = \frac{c_2}{6 S_{166}}\;. 
\end{equation}
Thus we need either $c_2 \neq 0$ or $c_2 \neq 2 c_1$, and the tadpole bound further constrains the allowed  $(c_1, c_2)$. Partition the positive-definite charge form as
\begin{equation}
 Q\equiv\begin{pmatrix}A&B\\B^\top&C\end{pmatrix},\qquad
 x_0\equiv-A^{-1}Bc\,;
\end{equation}
completing the square and plugging the explicit values gives
\begin{equation}
 Y=(x-x_0)^\top A(x-x_0)+4 (c_1^2 - c_1 c_2 + c_2^2)
 \label{eq:schur}
\end{equation}
We are looking for solutions with $Y = 36$; since $A$ is positive-definite, we thus have the condition
\begin{equation}
    (c_1^2 - c_1 c_2 + c_2^2) \leqslant9\;.\label{eq:c-conditions}
\end{equation}
When the inequality \eqref{eq:c-conditions} is saturated, $Y = 36$ requires $x = x_0$. This is realized by the six pairs
\[
 (-3,-3),\ (-3,0),\ (0,-3),\ (0,3),\ (3,0),\ (3,3)
\]
For all of these, the corresponding $x_0$ is however non-integer  so that there are no solutions in this sector. In addition to these, there are other 30 non-zero choice that satisfy \eqref{eq:c-conditions}. We also notice that a solution with a certain $c$ is mapped to another solution with $c \to -c$, so we only need to scan over 15 representatives.

We perform our search at fixed, $c = (c_1,c_2)$, and to we relax the it to a continuous search by factorizing $A=FF^\top$  and parametrizing
\begin{equation}
 x(w; c)=x_0+2 r\sqrt{9-\left(c_1^2 - c_1 c_2 + c_2^2\right)}\,\left(F^{T}\right)^{-1}\frac{w}{\|w\|}\;,
 \label{eq:relax}
\end{equation}
with
$w\in\mathbb{R}^{164}$. 
For $r =1$, the parametrization \eqref{eq:relax} automatically guarantees $Y = 36$.  However, since in the search in Sec.~\ref{sec:unconstr} we observed that the final rounding to exact integers often increases the charge from what is targeted in the loss, for this search we also experimented with $r = 1/4$ and $r = 1/16$.
All in all, in this search we use the loss function
\begin{equation}
\begin{aligned}
&\mathcal{L}(w;c,\xi,\lambda_1,\lambda_2)
 \equiv \left(1-\frac{s_\xi(a(w))}{84}\right)\\
&\qquad +\frac{\lambda_1}{166}
 \sum_{j=1}^{164}\sin^2(\pi x_j(w))
 +\lambda_2\left(w^T w-1\right)^2
\end{aligned}\;.
\end{equation}

As above, during the descent and at the end, we monitor the integrality loss separately, and round to integer $x_j$ when it's small. For those point we check charge and rank, and in this search we keep only the ones with $R = 84$ and $Y = 36$. 
This search found 7,232 new solution classes: ECD recovered 6,181 and Adam recovered 1,350, with 299 shared. Including previously known solutions, the collection contains 7,826 classes, counting a solution and its overall negative as one class. 

\subsubsection{Integer random walk}\label{sec:integer-local}

In the previous searches, we have already found 238\footnote{They were 258 but 20 were rediscovered} + 7826 different vacua with $R = 84, Y = 36$, and  $a_{165}$ or $a_{166}$ not zero. In this section, we look for nearby vacua starting from each of them. 

To do so, we design a walk on the integer lattice that starts from each of the previously known solutions; all the points we find along this walk that have $R = 84$ and $Y = 36$ are then stored.

We start the walk from each of the previously known vacua. A given vacuum is parametrized by an integer $x_0 \in \mathbb{Z}^{164}$, such that $z = ( x_0, c_1,c_2)$. With uniform probability, we choose one coordinate of $x_0$ and shift it by $+1$ or $-1$, with equal probability.  This new $\tilde x_0$ might not satisfy the tadpole condition $Y = 36$ anymore; to try to construct a new point with correct charge, we choose a pair of coordinates $i,j$ (excluding the shifted one) and we perturb $\tilde{x}_0 \to \tilde x_0 + N_1 e_i + N_2 e_j $. We try several repair pairs, combining pairs selected for their effect on the tadpole with randomly chosen ones. For each repair pair, the $Y = 36$ tadpole condition becomes a quadratic equation in $N_{1,2}$, which might or might not have integer solutions. We collect all the integer solutions we find from these repairs, discarding duplicates. Among these integer solutions, we uniformly sample a subset of candidates $\tilde x_0$. By construction, the sampled candidates are integer vectors of the form $z = (\tilde{x}_0, c_1, c_2)$ for which fluxes are quantized and $Y = 36$, but of which we do not know the rank. Evaluating this rank is the expensive operation, which we only perform on the sampled candidates. To decide the next point in the walk, we keep the candidate with highest rank we find. If its rank $R_{\text{new}}$ is larger than or equal to the current rank $R_{\text{current}}$, we use this point as next step in our walk, if the rank is lower, to encourage diversity, we might still move there with probability proportional to $e^{(R_\text{new}-R_{\text{current}})/T}$, for a certain temperature $T$, otherwise staying at the current point and repeating. The numerical settings are given in Appendix~\ref{app:numdetails-3}. 

In this way, starting from the 238+7826 vacua found with the continuous search, we found 3 145 477 new flux vectors with $R=84$ and $Y=36$.

\subsection{Counting inequivalent vacua}
Flux vectors related by a symmetry of the background describe the same vacuum, so the vacua found in the search should be counted up to such symmetries. There are three kinds of such transformations that act on the flux coefficients $A^{\bl}$ at the Fermat point and $\tau_0=e^{\pi i /3}$. The first are the permutations of the three cubic fields and of the three sextic fields, $S_3 \times S_3$, which act as $A^{\bl}\mapsto A^{\pi(\bl)}$. The second are the phase rotations of each LG field, $\mathbb Z_3^3 \times \mathbb Z_6^3$. They act as
\begin{equation}
    A^{\bl} \longmapsto\ \omega^{\,2\sum_{i=1}^{3}n_i l_i+\sum_{a=4}^{6}n_a l_a}\,A^{\bl},
\end{equation}
with $n_i$ defined modulo three and $n_a$ defined modulo six. The third is the stabilizer sub-group of $\tau_0$, $\mathbb Z_6 \subset SL(2, \mathbb Z)$, which acts by an overall phase on each coefficient, $A^{\bl}\mapsto\omega^{m}A^{\bl}$, and contains the overall sign of the flux. Then the full group acting on the flux vectors is
\begin{equation}
\Gamma=\frac{\mathbb Z_3^3\times\mathbb Z_6^3\times\mathbb Z_6}
{\mathbb Z_6}\rtimes\left(S_3\times S_3\right),\qquad
|\Gamma|=209\,952 .
\end{equation}
Modulo $\Gamma$, the integer walks yield $2\,086\,650$ inequivalent isolated vacua. 

We stress that the search is not exhaustive and hence $2\,086\,650$ is a lower bound on the total number of inequivalent fully stabilized vacua that saturate the tadpole. 

\section{Acknowledgments}
We thank Damian van de Heisteeg, Timm Wrase, Johannes Walcher, Miguel Morros, Cumrun Vafa, Shi Chen, Anindya Sengupta, Katrin Becker, Irene Valenzuela, Gonzalo F Casas, Mariana Graña, David Prieto, Claude Code and OpenAI Codex for discussions either directly on the content of this letter or on closely related topics. MR thanks the Simons Center for Physics and Geometry and the International Center for Theoretical Sciences, Bangalore, where part of this work was completed, for their hospitality. MR is supported by the ERC Starting Grant QGuide101042568 - StG 2021 and the Project ATR2023-145703 funded by
MCIN/AEI/10.13039/501100011033. GBDL's work was partly funded by France 2030,
reference ANR-23-IACL-0006. Some of the computing for this project was performed on the Sherlock cluster. We would like to thank Stanford University and Stanford Research Computing for providing computational resources and support that contributed to these research results. We also thank OpenAI for academic subscriptions.
\bibliography{refs}

\begin{thebibliography}{72}%
\makeatletter
\providecommand \@ifxundefined [1]{%
 \@ifx{#1\undefined}
}%
\providecommand \@ifnum [1]{%
 \ifnum #1\expandafter \@firstoftwo
 \else \expandafter \@secondoftwo
 \fi
}%
\providecommand \@ifx [1]{%
 \ifx #1\expandafter \@firstoftwo
 \else \expandafter \@secondoftwo
 \fi
}%
\providecommand \natexlab [1]{#1}%
\providecommand \enquote  [1]{``#1''}%
\providecommand \bibnamefont  [1]{#1}%
\providecommand \bibfnamefont [1]{#1}%
\providecommand \citenamefont [1]{#1}%
\providecommand \href@noop [0]{\@secondoftwo}%
\providecommand \href [0]{\begingroup \@sanitize@url \@href}%
\providecommand \@href[1]{\@@startlink{#1}\@@href}%
\providecommand \@@href[1]{\endgroup#1\@@endlink}%
\providecommand \@sanitize@url [0]{\catcode `\\12\catcode `\$12\catcode `\&12\catcode `\#12\catcode `\^12\catcode `\_12\catcode `\%12\relax}%
\providecommand \@@startlink[1]{}%
\providecommand \@@endlink[0]{}%
\providecommand \url  [0]{\begingroup\@sanitize@url \@url }%
\providecommand \@url [1]{\endgroup\@href {#1}{\urlprefix }}%
\providecommand \urlprefix  [0]{URL }%
\providecommand \Eprint [0]{\href }%
\providecommand \doibase [0]{https://doi.org/}%
\providecommand \selectlanguage [0]{\@gobble}%
\providecommand \bibinfo  [0]{\@secondoftwo}%
\providecommand \bibfield  [0]{\@secondoftwo}%
\providecommand \translation [1]{[#1]}%
\providecommand \BibitemOpen [0]{}%
\providecommand \bibitemStop [0]{}%
\providecommand \bibitemNoStop [0]{.\EOS\space}%
\providecommand \EOS [0]{\spacefactor3000\relax}%
\providecommand \BibitemShut  [1]{\csname bibitem#1\endcsname}%
\let\auto@bib@innerbib\@empty
\bibitem [{\citenamefont {Giddings}\ \emph {et~al.}(2002)\citenamefont {Giddings}, \citenamefont {Kachru},\ and\ \citenamefont {Polchinski}}]{Giddings:2001yu}%
  \BibitemOpen
  \bibfield  {author} {\bibinfo {author} {\bibfnamefont {S.~B.}\ \bibnamefont {Giddings}}, \bibinfo {author} {\bibfnamefont {S.}~\bibnamefont {Kachru}},\ and\ \bibinfo {author} {\bibfnamefont {J.}~\bibnamefont {Polchinski}},\ }\bibfield  {title} {\bibinfo {title} {{Hierarchies from fluxes in string compactifications}},\ }\href {https://doi.org/10.1103/PhysRevD.66.106006} {\bibfield  {journal} {\bibinfo  {journal} {Phys. Rev. D}\ }\textbf {\bibinfo {volume} {66}},\ \bibinfo {pages} {106006} (\bibinfo {year} {2002})},\ \Eprint {https://arxiv.org/abs/hep-th/0105097} {arXiv:hep-th/0105097} \BibitemShut {NoStop}%
\bibitem [{\citenamefont {Grimm}\ and\ \citenamefont {Louis}(2004)}]{Grimm:2004uq}%
  \BibitemOpen
  \bibfield  {author} {\bibinfo {author} {\bibfnamefont {T.~W.}\ \bibnamefont {Grimm}}\ and\ \bibinfo {author} {\bibfnamefont {J.}~\bibnamefont {Louis}},\ }\bibfield  {title} {\bibinfo {title} {{The Effective action of N = 1 Calabi-Yau orientifolds}},\ }\href {https://doi.org/10.1016/j.nuclphysb.2004.08.005} {\bibfield  {journal} {\bibinfo  {journal} {Nucl. Phys. B}\ }\textbf {\bibinfo {volume} {699}},\ \bibinfo {pages} {387} (\bibinfo {year} {2004})},\ \Eprint {https://arxiv.org/abs/hep-th/0403067} {arXiv:hep-th/0403067} \BibitemShut {NoStop}%
\bibitem [{\citenamefont {Grana}(2006)}]{Grana:2005jc}%
  \BibitemOpen
  \bibfield  {author} {\bibinfo {author} {\bibfnamefont {M.}~\bibnamefont {Grana}},\ }\bibfield  {title} {\bibinfo {title} {{Flux compactifications in string theory: A Comprehensive review}},\ }\href {https://doi.org/10.1016/j.physrep.2005.10.008} {\bibfield  {journal} {\bibinfo  {journal} {Phys. Rept.}\ }\textbf {\bibinfo {volume} {423}},\ \bibinfo {pages} {91} (\bibinfo {year} {2006})},\ \Eprint {https://arxiv.org/abs/hep-th/0509003} {arXiv:hep-th/0509003} \BibitemShut {NoStop}%
\bibitem [{\citenamefont {Douglas}\ and\ \citenamefont {Kachru}(2007)}]{Douglas:2006es}%
  \BibitemOpen
  \bibfield  {author} {\bibinfo {author} {\bibfnamefont {M.~R.}\ \bibnamefont {Douglas}}\ and\ \bibinfo {author} {\bibfnamefont {S.}~\bibnamefont {Kachru}},\ }\bibfield  {title} {\bibinfo {title} {{Flux compactification}},\ }\href {https://doi.org/10.1103/RevModPhys.79.733} {\bibfield  {journal} {\bibinfo  {journal} {Rev. Mod. Phys.}\ }\textbf {\bibinfo {volume} {79}},\ \bibinfo {pages} {733} (\bibinfo {year} {2007})},\ \Eprint {https://arxiv.org/abs/hep-th/0610102} {arXiv:hep-th/0610102} \BibitemShut {NoStop}%
\bibitem [{\citenamefont {Blumenhagen}\ \emph {et~al.}(2007)\citenamefont {Blumenhagen}, \citenamefont {Kors}, \citenamefont {Lust},\ and\ \citenamefont {Stieberger}}]{Blumenhagen:2006ci}%
  \BibitemOpen
  \bibfield  {author} {\bibinfo {author} {\bibfnamefont {R.}~\bibnamefont {Blumenhagen}}, \bibinfo {author} {\bibfnamefont {B.}~\bibnamefont {Kors}}, \bibinfo {author} {\bibfnamefont {D.}~\bibnamefont {Lust}},\ and\ \bibinfo {author} {\bibfnamefont {S.}~\bibnamefont {Stieberger}},\ }\bibfield  {title} {\bibinfo {title} {{Four-dimensional String Compactifications with D-Branes, Orientifolds and Fluxes}},\ }\href {https://doi.org/10.1016/j.physrep.2007.04.003} {\bibfield  {journal} {\bibinfo  {journal} {Phys. Rept.}\ }\textbf {\bibinfo {volume} {445}},\ \bibinfo {pages} {1} (\bibinfo {year} {2007})},\ \Eprint {https://arxiv.org/abs/hep-th/0610327} {arXiv:hep-th/0610327} \BibitemShut {NoStop}%
\bibitem [{\citenamefont {Gukov}\ \emph {et~al.}(2000)\citenamefont {Gukov}, \citenamefont {Vafa},\ and\ \citenamefont {Witten}}]{Gukov:1999ya}%
  \BibitemOpen
  \bibfield  {author} {\bibinfo {author} {\bibfnamefont {S.}~\bibnamefont {Gukov}}, \bibinfo {author} {\bibfnamefont {C.}~\bibnamefont {Vafa}},\ and\ \bibinfo {author} {\bibfnamefont {E.}~\bibnamefont {Witten}},\ }\bibfield  {title} {\bibinfo {title} {{CFT's from Calabi-Yau four folds}},\ }\href {https://doi.org/10.1016/S0550-3213(00)00373-4} {\bibfield  {journal} {\bibinfo  {journal} {Nucl. Phys. B}\ }\textbf {\bibinfo {volume} {584}},\ \bibinfo {pages} {69} (\bibinfo {year} {2000})},\ \Eprint {https://arxiv.org/abs/hep-th/9906070} {arXiv:hep-th/9906070} \BibitemShut {NoStop}%
\bibitem [{\citenamefont {Becker}\ \emph {et~al.}(2007)\citenamefont {Becker}, \citenamefont {Becker}, \citenamefont {Vafa},\ and\ \citenamefont {Walcher}}]{Becker:2006ks}%
  \BibitemOpen
  \bibfield  {author} {\bibinfo {author} {\bibfnamefont {K.}~\bibnamefont {Becker}}, \bibinfo {author} {\bibfnamefont {M.}~\bibnamefont {Becker}}, \bibinfo {author} {\bibfnamefont {C.}~\bibnamefont {Vafa}},\ and\ \bibinfo {author} {\bibfnamefont {J.}~\bibnamefont {Walcher}},\ }\bibfield  {title} {\bibinfo {title} {{Moduli Stabilization in Non-Geometric Backgrounds}},\ }\href {https://doi.org/10.1016/j.nuclphysb.2007.01.034} {\bibfield  {journal} {\bibinfo  {journal} {Nucl. Phys. B}\ }\textbf {\bibinfo {volume} {770}},\ \bibinfo {pages} {1} (\bibinfo {year} {2007})},\ \Eprint {https://arxiv.org/abs/hep-th/0611001} {arXiv:hep-th/0611001} \BibitemShut {NoStop}%
\bibitem [{\citenamefont {Kachru}\ \emph {et~al.}(2003)\citenamefont {Kachru}, \citenamefont {Kallosh}, \citenamefont {Linde},\ and\ \citenamefont {Trivedi}}]{Kachru:2003aw}%
  \BibitemOpen
  \bibfield  {author} {\bibinfo {author} {\bibfnamefont {S.}~\bibnamefont {Kachru}}, \bibinfo {author} {\bibfnamefont {R.}~\bibnamefont {Kallosh}}, \bibinfo {author} {\bibfnamefont {A.~D.}\ \bibnamefont {Linde}},\ and\ \bibinfo {author} {\bibfnamefont {S.~P.}\ \bibnamefont {Trivedi}},\ }\bibfield  {title} {\bibinfo {title} {{De Sitter vacua in string theory}},\ }\href {https://doi.org/10.1103/PhysRevD.68.046005} {\bibfield  {journal} {\bibinfo  {journal} {Phys. Rev. D}\ }\textbf {\bibinfo {volume} {68}},\ \bibinfo {pages} {046005} (\bibinfo {year} {2003})},\ \Eprint {https://arxiv.org/abs/hep-th/0301240} {arXiv:hep-th/0301240} \BibitemShut {NoStop}%
\bibitem [{\citenamefont {Denef}\ \emph {et~al.}(2004)\citenamefont {Denef}, \citenamefont {Douglas},\ and\ \citenamefont {Florea}}]{Denef:2004dm}%
  \BibitemOpen
  \bibfield  {author} {\bibinfo {author} {\bibfnamefont {F.}~\bibnamefont {Denef}}, \bibinfo {author} {\bibfnamefont {M.~R.}\ \bibnamefont {Douglas}},\ and\ \bibinfo {author} {\bibfnamefont {B.}~\bibnamefont {Florea}},\ }\bibfield  {title} {\bibinfo {title} {{Building a better racetrack}},\ }\href {https://doi.org/10.1088/1126-6708/2004/06/034} {\bibfield  {journal} {\bibinfo  {journal} {JHEP}\ }\textbf {\bibinfo {volume} {06}},\ \bibinfo {pages} {034}},\ \Eprint {https://arxiv.org/abs/hep-th/0404257} {arXiv:hep-th/0404257} \BibitemShut {NoStop}%
\bibitem [{\citenamefont {Denef}\ \emph {et~al.}(2005)\citenamefont {Denef}, \citenamefont {Douglas}, \citenamefont {Florea}, \citenamefont {Grassi},\ and\ \citenamefont {Kachru}}]{Denef:2005mm}%
  \BibitemOpen
  \bibfield  {author} {\bibinfo {author} {\bibfnamefont {F.}~\bibnamefont {Denef}}, \bibinfo {author} {\bibfnamefont {M.~R.}\ \bibnamefont {Douglas}}, \bibinfo {author} {\bibfnamefont {B.}~\bibnamefont {Florea}}, \bibinfo {author} {\bibfnamefont {A.}~\bibnamefont {Grassi}},\ and\ \bibinfo {author} {\bibfnamefont {S.}~\bibnamefont {Kachru}},\ }\bibfield  {title} {\bibinfo {title} {{Fixing all moduli in a simple f-theory compactification}},\ }\href {https://doi.org/10.4310/ATMP.2005.v9.n6.a1} {\bibfield  {journal} {\bibinfo  {journal} {Adv. Theor. Math. Phys.}\ }\textbf {\bibinfo {volume} {9}},\ \bibinfo {pages} {861} (\bibinfo {year} {2005})},\ \Eprint {https://arxiv.org/abs/hep-th/0503124} {arXiv:hep-th/0503124} \BibitemShut {NoStop}%
\bibitem [{\citenamefont {Giryavets}\ \emph {et~al.}(2004)\citenamefont {Giryavets}, \citenamefont {Kachru}, \citenamefont {Tripathy},\ and\ \citenamefont {Trivedi}}]{Giryavets:2003vd}%
  \BibitemOpen
  \bibfield  {author} {\bibinfo {author} {\bibfnamefont {A.}~\bibnamefont {Giryavets}}, \bibinfo {author} {\bibfnamefont {S.}~\bibnamefont {Kachru}}, \bibinfo {author} {\bibfnamefont {P.~K.}\ \bibnamefont {Tripathy}},\ and\ \bibinfo {author} {\bibfnamefont {S.~P.}\ \bibnamefont {Trivedi}},\ }\bibfield  {title} {\bibinfo {title} {{Flux compactifications on Calabi-Yau threefolds}},\ }\href {https://doi.org/10.1088/1126-6708/2004/04/003} {\bibfield  {journal} {\bibinfo  {journal} {JHEP}\ }\textbf {\bibinfo {volume} {04}},\ \bibinfo {pages} {003}},\ \Eprint {https://arxiv.org/abs/hep-th/0312104} {arXiv:hep-th/0312104} \BibitemShut {NoStop}%
\bibitem [{\citenamefont {Strominger}\ \emph {et~al.}(1996)\citenamefont {Strominger}, \citenamefont {Yau},\ and\ \citenamefont {Zaslow}}]{Strominger:1996it}%
  \BibitemOpen
  \bibfield  {author} {\bibinfo {author} {\bibfnamefont {A.}~\bibnamefont {Strominger}}, \bibinfo {author} {\bibfnamefont {S.-T.}\ \bibnamefont {Yau}},\ and\ \bibinfo {author} {\bibfnamefont {E.}~\bibnamefont {Zaslow}},\ }\bibfield  {title} {\bibinfo {title} {{Mirror symmetry is T duality}},\ }\href {https://doi.org/10.1016/0550-3213(96)00434-8} {\bibfield  {journal} {\bibinfo  {journal} {Nucl. Phys. B}\ }\textbf {\bibinfo {volume} {479}},\ \bibinfo {pages} {243} (\bibinfo {year} {1996})},\ \Eprint {https://arxiv.org/abs/hep-th/9606040} {arXiv:hep-th/9606040} \BibitemShut {NoStop}%
\bibitem [{\citenamefont {Logan}(2018)}]{Logan_2018}%
  \BibitemOpen
  \bibfield  {author} {\bibinfo {author} {\bibfnamefont {A.}~\bibnamefont {Logan}},\ }\bibfield  {title} {\bibinfo {title} {New realizations of modular forms in {Calabi--Yau} threefolds arising from {$\phi^4$} theory},\ }\href {https://doi.org/10.1016/j.jnt.2017.08.025} {\bibfield  {journal} {\bibinfo  {journal} {Journal of Number Theory}\ }\textbf {\bibinfo {volume} {184}},\ \bibinfo {pages} {342} (\bibinfo {year} {2018})}\BibitemShut {NoStop}%
\bibitem [{\citenamefont {Candelas}\ \emph {et~al.}(1993)\citenamefont {Candelas}, \citenamefont {Derrick},\ and\ \citenamefont {Parkes}}]{Candelas:1993nd}%
  \BibitemOpen
  \bibfield  {author} {\bibinfo {author} {\bibfnamefont {P.}~\bibnamefont {Candelas}}, \bibinfo {author} {\bibfnamefont {E.}~\bibnamefont {Derrick}},\ and\ \bibinfo {author} {\bibfnamefont {L.}~\bibnamefont {Parkes}},\ }\bibfield  {title} {\bibinfo {title} {{Generalized Calabi-Yau manifolds and the mirror of a rigid manifold}},\ }\href {https://doi.org/10.1016/0550-3213(93)90276-U} {\bibfield  {journal} {\bibinfo  {journal} {Nucl. Phys. B}\ }\textbf {\bibinfo {volume} {407}},\ \bibinfo {pages} {115} (\bibinfo {year} {1993})},\ \Eprint {https://arxiv.org/abs/hep-th/9304045} {arXiv:hep-th/9304045} \BibitemShut {NoStop}%
\bibitem [{\citenamefont {Boucher}\ \emph {et~al.}(1986)\citenamefont {Boucher}, \citenamefont {Friedan},\ and\ \citenamefont {Kent}}]{Boucher:1986bh}%
  \BibitemOpen
  \bibfield  {author} {\bibinfo {author} {\bibfnamefont {W.}~\bibnamefont {Boucher}}, \bibinfo {author} {\bibfnamefont {D.}~\bibnamefont {Friedan}},\ and\ \bibinfo {author} {\bibfnamefont {A.}~\bibnamefont {Kent}},\ }\bibfield  {title} {\bibinfo {title} {{Determinant Formulae and Unitarity for the N=2 Superconformal Algebras in Two-Dimensions or Exact Results on String Compactification}},\ }\href {https://doi.org/10.1016/0370-2693(86)90260-1} {\bibfield  {journal} {\bibinfo  {journal} {Phys. Lett. B}\ }\textbf {\bibinfo {volume} {172}},\ \bibinfo {pages} {316} (\bibinfo {year} {1986})}\BibitemShut {NoStop}%
\bibitem [{\citenamefont {Gepner}(1988)}]{Gepner:1987qi}%
  \BibitemOpen
  \bibfield  {author} {\bibinfo {author} {\bibfnamefont {D.}~\bibnamefont {Gepner}},\ }\bibfield  {title} {\bibinfo {title} {{Space-Time Supersymmetry in Compactified String Theory and Superconformal Models}},\ }\href {https://doi.org/10.1016/0550-3213(88)90397-5} {\bibfield  {journal} {\bibinfo  {journal} {Nucl. Phys. B}\ }\textbf {\bibinfo {volume} {296}},\ \bibinfo {pages} {757} (\bibinfo {year} {1988})}\BibitemShut {NoStop}%
\bibitem [{\citenamefont {Banks}\ \emph {et~al.}(1988)\citenamefont {Banks}, \citenamefont {Dixon}, \citenamefont {Friedan},\ and\ \citenamefont {Martinec}}]{Banks:1987cy}%
  \BibitemOpen
  \bibfield  {author} {\bibinfo {author} {\bibfnamefont {T.}~\bibnamefont {Banks}}, \bibinfo {author} {\bibfnamefont {L.~J.}\ \bibnamefont {Dixon}}, \bibinfo {author} {\bibfnamefont {D.}~\bibnamefont {Friedan}},\ and\ \bibinfo {author} {\bibfnamefont {E.~J.}\ \bibnamefont {Martinec}},\ }\bibfield  {title} {\bibinfo {title} {{Phenomenology and Conformal Field Theory Or Can String Theory Predict the Weak Mixing Angle?}},\ }\href {https://doi.org/10.1016/0550-3213(88)90551-2} {\bibfield  {journal} {\bibinfo  {journal} {Nucl. Phys. B}\ }\textbf {\bibinfo {volume} {299}},\ \bibinfo {pages} {613} (\bibinfo {year} {1988})}\BibitemShut {NoStop}%
\bibitem [{\citenamefont {Ooguri}\ \emph {et~al.}(1996)\citenamefont {Ooguri}, \citenamefont {Oz},\ and\ \citenamefont {Yin}}]{Ooguri:1996ck}%
  \BibitemOpen
  \bibfield  {author} {\bibinfo {author} {\bibfnamefont {H.}~\bibnamefont {Ooguri}}, \bibinfo {author} {\bibfnamefont {Y.}~\bibnamefont {Oz}},\ and\ \bibinfo {author} {\bibfnamefont {Z.}~\bibnamefont {Yin}},\ }\bibfield  {title} {\bibinfo {title} {{D-branes on Calabi-Yau spaces and their mirrors}},\ }\href {https://doi.org/10.1016/0550-3213(96)00379-3} {\bibfield  {journal} {\bibinfo  {journal} {Nucl. Phys. B}\ }\textbf {\bibinfo {volume} {477}},\ \bibinfo {pages} {407} (\bibinfo {year} {1996})},\ \Eprint {https://arxiv.org/abs/hep-th/9606112} {arXiv:hep-th/9606112} \BibitemShut {NoStop}%
\bibitem [{\citenamefont {Brunner}\ \emph {et~al.}(2000)\citenamefont {Brunner}, \citenamefont {Douglas}, \citenamefont {Lawrence},\ and\ \citenamefont {Romelsberger}}]{Brunner:1999jq}%
  \BibitemOpen
  \bibfield  {author} {\bibinfo {author} {\bibfnamefont {I.}~\bibnamefont {Brunner}}, \bibinfo {author} {\bibfnamefont {M.~R.}\ \bibnamefont {Douglas}}, \bibinfo {author} {\bibfnamefont {A.~E.}\ \bibnamefont {Lawrence}},\ and\ \bibinfo {author} {\bibfnamefont {C.}~\bibnamefont {Romelsberger}},\ }\bibfield  {title} {\bibinfo {title} {{D-branes on the quintic}},\ }\href {https://doi.org/10.1088/1126-6708/2000/08/015} {\bibfield  {journal} {\bibinfo  {journal} {JHEP}\ }\textbf {\bibinfo {volume} {08}},\ \bibinfo {pages} {015}},\ \Eprint {https://arxiv.org/abs/hep-th/9906200} {arXiv:hep-th/9906200} \BibitemShut {NoStop}%
\bibitem [{\citenamefont {Cecotti}\ and\ \citenamefont {Vafa}(1991)}]{Cecotti:1991me}%
  \BibitemOpen
  \bibfield  {author} {\bibinfo {author} {\bibfnamefont {S.}~\bibnamefont {Cecotti}}\ and\ \bibinfo {author} {\bibfnamefont {C.}~\bibnamefont {Vafa}},\ }\bibfield  {title} {\bibinfo {title} {{Topological antitopological fusion}},\ }\href {https://doi.org/10.1016/0550-3213(91)90021-O} {\bibfield  {journal} {\bibinfo  {journal} {Nucl. Phys. B}\ }\textbf {\bibinfo {volume} {367}},\ \bibinfo {pages} {359} (\bibinfo {year} {1991})}\BibitemShut {NoStop}%
\bibitem [{\citenamefont {Lerche}\ \emph {et~al.}(1989)\citenamefont {Lerche}, \citenamefont {Vafa},\ and\ \citenamefont {Warner}}]{Lerche:1989uy}%
  \BibitemOpen
  \bibfield  {author} {\bibinfo {author} {\bibfnamefont {W.}~\bibnamefont {Lerche}}, \bibinfo {author} {\bibfnamefont {C.}~\bibnamefont {Vafa}},\ and\ \bibinfo {author} {\bibfnamefont {N.~P.}\ \bibnamefont {Warner}},\ }\bibfield  {title} {\bibinfo {title} {{Chiral Rings in N=2 Superconformal Theories}},\ }\href {https://doi.org/10.1016/0550-3213(89)90474-4} {\bibfield  {journal} {\bibinfo  {journal} {Nucl. Phys. B}\ }\textbf {\bibinfo {volume} {324}},\ \bibinfo {pages} {427} (\bibinfo {year} {1989})}\BibitemShut {NoStop}%
\bibitem [{\citenamefont {Schwimmer}\ and\ \citenamefont {Seiberg}(1987)}]{Schwimmer:1986mf}%
  \BibitemOpen
  \bibfield  {author} {\bibinfo {author} {\bibfnamefont {A.}~\bibnamefont {Schwimmer}}\ and\ \bibinfo {author} {\bibfnamefont {N.}~\bibnamefont {Seiberg}},\ }\bibfield  {title} {\bibinfo {title} {{Comments on the N=2, N=3, N=4 Superconformal Algebras in Two-Dimensions}},\ }\href {https://doi.org/10.1016/0370-2693(87)90566-1} {\bibfield  {journal} {\bibinfo  {journal} {Phys. Lett. B}\ }\textbf {\bibinfo {volume} {184}},\ \bibinfo {pages} {191} (\bibinfo {year} {1987})}\BibitemShut {NoStop}%
\bibitem [{\citenamefont {Martinec}(1989)}]{Martinec:1988zu}%
  \BibitemOpen
  \bibfield  {author} {\bibinfo {author} {\bibfnamefont {E.~J.}\ \bibnamefont {Martinec}},\ }\bibfield  {title} {\bibinfo {title} {{Algebraic Geometry and Effective Lagrangians}},\ }\href {https://doi.org/10.1016/0370-2693(89)90074-9} {\bibfield  {journal} {\bibinfo  {journal} {Phys. Lett. B}\ }\textbf {\bibinfo {volume} {217}},\ \bibinfo {pages} {431} (\bibinfo {year} {1989})}\BibitemShut {NoStop}%
\bibitem [{\citenamefont {Vafa}\ and\ \citenamefont {Warner}(1989)}]{Vafa:1988uu}%
  \BibitemOpen
  \bibfield  {author} {\bibinfo {author} {\bibfnamefont {C.}~\bibnamefont {Vafa}}\ and\ \bibinfo {author} {\bibfnamefont {N.~P.}\ \bibnamefont {Warner}},\ }\bibfield  {title} {\bibinfo {title} {{Catastrophes and the Classification of Conformal Theories}},\ }\href {https://doi.org/10.1016/0370-2693(89)90473-5} {\bibfield  {journal} {\bibinfo  {journal} {Phys. Lett. B}\ }\textbf {\bibinfo {volume} {218}},\ \bibinfo {pages} {51} (\bibinfo {year} {1989})}\BibitemShut {NoStop}%
\bibitem [{\citenamefont {Greene}\ \emph {et~al.}(1989)\citenamefont {Greene}, \citenamefont {Vafa},\ and\ \citenamefont {Warner}}]{Greene:1988ut}%
  \BibitemOpen
  \bibfield  {author} {\bibinfo {author} {\bibfnamefont {B.~R.}\ \bibnamefont {Greene}}, \bibinfo {author} {\bibfnamefont {C.}~\bibnamefont {Vafa}},\ and\ \bibinfo {author} {\bibfnamefont {N.~P.}\ \bibnamefont {Warner}},\ }\bibfield  {title} {\bibinfo {title} {{Calabi-Yau Manifolds and Renormalization Group Flows}},\ }\href {https://doi.org/10.1016/0550-3213(89)90471-9} {\bibfield  {journal} {\bibinfo  {journal} {Nucl. Phys. B}\ }\textbf {\bibinfo {volume} {324}},\ \bibinfo {pages} {371} (\bibinfo {year} {1989})}\BibitemShut {NoStop}%
\bibitem [{\citenamefont {Witten}(1993)}]{Witten:1993yc}%
  \BibitemOpen
  \bibfield  {author} {\bibinfo {author} {\bibfnamefont {E.}~\bibnamefont {Witten}},\ }\bibfield  {title} {\bibinfo {title} {{Phases of N=2 theories in two-dimensions}},\ }\href {https://doi.org/10.1016/0550-3213(93)90033-L} {\bibfield  {journal} {\bibinfo  {journal} {Nucl. Phys. B}\ }\textbf {\bibinfo {volume} {403}},\ \bibinfo {pages} {159} (\bibinfo {year} {1993})},\ \Eprint {https://arxiv.org/abs/hep-th/9301042} {arXiv:hep-th/9301042} \BibitemShut {NoStop}%
\bibitem [{\citenamefont {Witten}(1994)}]{Witten:1993jg}%
  \BibitemOpen
  \bibfield  {author} {\bibinfo {author} {\bibfnamefont {E.}~\bibnamefont {Witten}},\ }\bibfield  {title} {\bibinfo {title} {{On the Landau-Ginzburg description of N=2 minimal models}},\ }\href {https://doi.org/10.1142/S0217751X9400193X} {\bibfield  {journal} {\bibinfo  {journal} {Int. J. Mod. Phys. A}\ }\textbf {\bibinfo {volume} {9}},\ \bibinfo {pages} {4783} (\bibinfo {year} {1994})},\ \Eprint {https://arxiv.org/abs/hep-th/9304026} {arXiv:hep-th/9304026} \BibitemShut {NoStop}%
\bibitem [{\citenamefont {Vafa}(1989)}]{Vafa:1989xc}%
  \BibitemOpen
  \bibfield  {author} {\bibinfo {author} {\bibfnamefont {C.}~\bibnamefont {Vafa}},\ }\bibfield  {title} {\bibinfo {title} {{String Vacua and Orbifoldized L-G Models}},\ }\href {https://doi.org/10.1142/S0217732389001350} {\bibfield  {journal} {\bibinfo  {journal} {Mod. Phys. Lett. A}\ }\textbf {\bibinfo {volume} {4}},\ \bibinfo {pages} {1169} (\bibinfo {year} {1989})}\BibitemShut {NoStop}%
\bibitem [{\citenamefont {Intriligator}\ and\ \citenamefont {Vafa}(1990)}]{Intriligator:1990ua}%
  \BibitemOpen
  \bibfield  {author} {\bibinfo {author} {\bibfnamefont {K.~A.}\ \bibnamefont {Intriligator}}\ and\ \bibinfo {author} {\bibfnamefont {C.}~\bibnamefont {Vafa}},\ }\bibfield  {title} {\bibinfo {title} {{LANDAU-GINZBURG ORBIFOLDS}},\ }\href {https://doi.org/10.1016/0550-3213(90)90535-L} {\bibfield  {journal} {\bibinfo  {journal} {Nucl. Phys. B}\ }\textbf {\bibinfo {volume} {339}},\ \bibinfo {pages} {95} (\bibinfo {year} {1990})}\BibitemShut {NoStop}%
\bibitem [{\citenamefont {Chen}\ \emph {et~al.}(2025)\citenamefont {Chen}, \citenamefont {van~de Heisteeg},\ and\ \citenamefont {Vafa}}]{Chen:2025rkb}%
  \BibitemOpen
  \bibfield  {author} {\bibinfo {author} {\bibfnamefont {S.}~\bibnamefont {Chen}}, \bibinfo {author} {\bibfnamefont {D.}~\bibnamefont {van~de Heisteeg}},\ and\ \bibinfo {author} {\bibfnamefont {C.}~\bibnamefont {Vafa}},\ }\bibfield  {title} {\bibinfo {title} {{Symmetries and M-theory-like vacua in four dimensions}},\ }\href {https://doi.org/10.1007/JHEP07(2025)258} {\bibfield  {journal} {\bibinfo  {journal} {JHEP}\ }\textbf {\bibinfo {volume} {07}},\ \bibinfo {pages} {258}},\ \Eprint {https://arxiv.org/abs/2503.16599} {arXiv:2503.16599 [hep-th]} \BibitemShut {NoStop}%
\bibitem [{\citenamefont {Hori}\ \emph {et~al.}(2000)\citenamefont {Hori}, \citenamefont {Iqbal},\ and\ \citenamefont {Vafa}}]{HoriIqbalVafa}%
  \BibitemOpen
  \bibfield  {author} {\bibinfo {author} {\bibfnamefont {K.}~\bibnamefont {Hori}}, \bibinfo {author} {\bibfnamefont {A.}~\bibnamefont {Iqbal}},\ and\ \bibinfo {author} {\bibfnamefont {C.}~\bibnamefont {Vafa}},\ }\href@noop {} {\bibinfo {title} {{D-branes and mirror symmetry}}} (\bibinfo {year} {2000}),\ \Eprint {https://arxiv.org/abs/hep-th/0005247} {arXiv:hep-th/0005247} \BibitemShut {NoStop}%
\bibitem [{\citenamefont {Becker}\ \emph {et~al.}(2022)\citenamefont {Becker}, \citenamefont {Gonzalo}, \citenamefont {Walcher},\ and\ \citenamefont {Wrase}}]{Becker:2022hse}%
  \BibitemOpen
  \bibfield  {author} {\bibinfo {author} {\bibfnamefont {K.}~\bibnamefont {Becker}}, \bibinfo {author} {\bibfnamefont {E.}~\bibnamefont {Gonzalo}}, \bibinfo {author} {\bibfnamefont {J.}~\bibnamefont {Walcher}},\ and\ \bibinfo {author} {\bibfnamefont {T.}~\bibnamefont {Wrase}},\ }\bibfield  {title} {\bibinfo {title} {{Fluxes, vacua, and tadpoles meet Landau-Ginzburg and Fermat}},\ }\href {https://doi.org/10.1007/JHEP12(2022)083} {\bibfield  {journal} {\bibinfo  {journal} {JHEP}\ }\textbf {\bibinfo {volume} {12}},\ \bibinfo {pages} {083}},\ \Eprint {https://arxiv.org/abs/2210.03706} {arXiv:2210.03706 [hep-th]} \BibitemShut {NoStop}%
\bibitem [{\citenamefont {Becker}\ \emph {et~al.}(2023)\citenamefont {Becker}, \citenamefont {Brady},\ and\ \citenamefont {Sengupta}}]{Becker:2023rqi}%
  \BibitemOpen
  \bibfield  {author} {\bibinfo {author} {\bibfnamefont {K.}~\bibnamefont {Becker}}, \bibinfo {author} {\bibfnamefont {N.}~\bibnamefont {Brady}},\ and\ \bibinfo {author} {\bibfnamefont {A.}~\bibnamefont {Sengupta}},\ }\bibfield  {title} {\bibinfo {title} {{On fluxes in the 1$^{9}$ Landau-Ginzburg model}},\ }\href {https://doi.org/10.1007/JHEP11(2023)152} {\bibfield  {journal} {\bibinfo  {journal} {JHEP}\ }\textbf {\bibinfo {volume} {11}},\ \bibinfo {pages} {152}},\ \Eprint {https://arxiv.org/abs/2310.00770} {arXiv:2310.00770} \BibitemShut {NoStop}%
\bibitem [{\citenamefont {Becker}\ \emph {et~al.}(2024{\natexlab{a}})\citenamefont {Becker}, \citenamefont {Rajaguru}, \citenamefont {Sengupta}, \citenamefont {Walcher},\ and\ \citenamefont {Wrase}}]{Becker:2024ijy}%
  \BibitemOpen
  \bibfield  {author} {\bibinfo {author} {\bibfnamefont {K.}~\bibnamefont {Becker}}, \bibinfo {author} {\bibfnamefont {M.}~\bibnamefont {Rajaguru}}, \bibinfo {author} {\bibfnamefont {A.}~\bibnamefont {Sengupta}}, \bibinfo {author} {\bibfnamefont {J.}~\bibnamefont {Walcher}},\ and\ \bibinfo {author} {\bibfnamefont {T.}~\bibnamefont {Wrase}},\ }\bibfield  {title} {\bibinfo {title} {{Stabilizing massless fields with fluxes in Landau-Ginzburg models}},\ }\href {https://doi.org/10.1007/JHEP08(2024)069} {\bibfield  {journal} {\bibinfo  {journal} {JHEP}\ }\textbf {\bibinfo {volume} {08}},\ \bibinfo {pages} {069}},\ \Eprint {https://arxiv.org/abs/2406.03435} {arXiv:2406.03435 [hep-th]} \BibitemShut {NoStop}%
\bibitem [{\citenamefont {Rajaguru}\ \emph {et~al.}(2024)\citenamefont {Rajaguru}, \citenamefont {Sengupta},\ and\ \citenamefont {Wrase}}]{Rajaguru:2024emw}%
  \BibitemOpen
  \bibfield  {author} {\bibinfo {author} {\bibfnamefont {M.}~\bibnamefont {Rajaguru}}, \bibinfo {author} {\bibfnamefont {A.}~\bibnamefont {Sengupta}},\ and\ \bibinfo {author} {\bibfnamefont {T.}~\bibnamefont {Wrase}},\ }\bibfield  {title} {\bibinfo {title} {{Fully stabilized Minkowski vacua in the 2$^{6}$ Landau-Ginzburg model}},\ }\href {https://doi.org/10.1007/JHEP10(2024)095} {\bibfield  {journal} {\bibinfo  {journal} {JHEP}\ }\textbf {\bibinfo {volume} {10}},\ \bibinfo {pages} {095}},\ \Eprint {https://arxiv.org/abs/2407.16756} {arXiv:2407.16756 [hep-th]} \BibitemShut {NoStop}%
\bibitem [{\citenamefont {Becker}\ \emph {et~al.}(2024{\natexlab{b}})\citenamefont {Becker}, \citenamefont {Brady}, \citenamefont {Gra\~na}, \citenamefont {Morros}, \citenamefont {Sengupta},\ and\ \citenamefont {You}}]{Becker:2024ayh}%
  \BibitemOpen
  \bibfield  {author} {\bibinfo {author} {\bibfnamefont {K.}~\bibnamefont {Becker}}, \bibinfo {author} {\bibfnamefont {N.}~\bibnamefont {Brady}}, \bibinfo {author} {\bibfnamefont {M.}~\bibnamefont {Gra\~na}}, \bibinfo {author} {\bibfnamefont {M.}~\bibnamefont {Morros}}, \bibinfo {author} {\bibfnamefont {A.}~\bibnamefont {Sengupta}},\ and\ \bibinfo {author} {\bibfnamefont {Q.}~\bibnamefont {You}},\ }\bibfield  {title} {\bibinfo {title} {{Tadpole conjecture in non-geometric backgrounds}},\ }\href {https://doi.org/10.1007/JHEP10(2024)021} {\bibfield  {journal} {\bibinfo  {journal} {JHEP}\ }\textbf {\bibinfo {volume} {10}},\ \bibinfo {pages} {021}},\ \Eprint {https://arxiv.org/abs/2407.16758} {arXiv:2407.16758} \BibitemShut {NoStop}%
\bibitem [{\citenamefont {Morros}\ \emph {et~al.}(2026)\citenamefont {Morros}, \citenamefont {Walcher},\ and\ \citenamefont {You}}]{Morros:2026yyi}%
  \BibitemOpen
  \bibfield  {author} {\bibinfo {author} {\bibfnamefont {M.}~\bibnamefont {Morros}}, \bibinfo {author} {\bibfnamefont {J.}~\bibnamefont {Walcher}},\ and\ \bibinfo {author} {\bibfnamefont {Q.}~\bibnamefont {You}},\ }\href@noop {} {\bibinfo {title} {{Orientifolds of Gepner models without K{\"a}hler moduli}}} (\bibinfo {year} {2026}),\ \Eprint {https://arxiv.org/abs/2606.28511} {arXiv:2606.28511 [hep-th]} \BibitemShut {NoStop}%
\bibitem [{\citenamefont {Mohseni}\ and\ \citenamefont {Vafa}(2026)}]{Mohseni:2025tig}%
  \BibitemOpen
  \bibfield  {author} {\bibinfo {author} {\bibfnamefont {A.}~\bibnamefont {Mohseni}}\ and\ \bibinfo {author} {\bibfnamefont {C.}~\bibnamefont {Vafa}},\ }\bibfield  {title} {\bibinfo {title} {{Symmetry points of $ \mathcal{N}=1 $ modular geometry}},\ }\href {https://doi.org/10.1007/JHEP02(2026)202} {\bibfield  {journal} {\bibinfo  {journal} {JHEP}\ }\textbf {\bibinfo {volume} {02}},\ \bibinfo {pages} {202}},\ \Eprint {https://arxiv.org/abs/2510.19927} {arXiv:2510.19927 [hep-th]} \BibitemShut {NoStop}%
\bibitem [{\citenamefont {Castellano}\ \emph {et~al.}(2026)\citenamefont {Castellano}, \citenamefont {Chen},\ and\ \citenamefont {Vafa}}]{Castellano:2026wtv}%
  \BibitemOpen
  \bibfield  {author} {\bibinfo {author} {\bibfnamefont {A.}~\bibnamefont {Castellano}}, \bibinfo {author} {\bibfnamefont {S.}~\bibnamefont {Chen}},\ and\ \bibinfo {author} {\bibfnamefont {C.}~\bibnamefont {Vafa}},\ }\href@noop {} {\bibinfo {title} {{Orbifolds and Non-perturbative Symmetry Points}}} (\bibinfo {year} {2026}),\ \Eprint {https://arxiv.org/abs/2612.04526} {arXiv:2612.04526 [hep-th]} \BibitemShut {NoStop}%
\bibitem [{\citenamefont {Mohseni}(2026)}]{Mohseni:2026ueo}%
  \BibitemOpen
  \bibfield  {author} {\bibinfo {author} {\bibfnamefont {A.}~\bibnamefont {Mohseni}},\ }\href@noop {} {\bibinfo {title} {{Type IIB moduli space and its symmetry points from the four-graviton amplitude}}} (\bibinfo {year} {2026}),\ \Eprint {https://arxiv.org/abs/2612.11903} {arXiv:2612.11903 [hep-th]} \BibitemShut {NoStop}%
\bibitem [{\citenamefont {Baykara}\ \emph {et~al.}(2026)\citenamefont {Baykara}, \citenamefont {Chen},\ and\ \citenamefont {Vafa}}]{Baykara:2026jzs}%
  \BibitemOpen
  \bibfield  {author} {\bibinfo {author} {\bibfnamefont {Z.~K.}\ \bibnamefont {Baykara}}, \bibinfo {author} {\bibfnamefont {S.}~\bibnamefont {Chen}},\ and\ \bibinfo {author} {\bibfnamefont {C.}~\bibnamefont {Vafa}},\ }\href@noop {} {\bibinfo {title} {{Isolated Critical Points for Scherk-Schwarz Compactifications of M-theory}}} (\bibinfo {year} {2026}),\ \Eprint {https://arxiv.org/abs/2605.16484} {arXiv:2605.16484 [hep-th]} \BibitemShut {NoStop}%
\bibitem [{\citenamefont {Gepner}(1987)}]{Gepner:1987vz}%
  \BibitemOpen
  \bibfield  {author} {\bibinfo {author} {\bibfnamefont {D.}~\bibnamefont {Gepner}},\ }\bibfield  {title} {\bibinfo {title} {{Exactly Solvable String Compactifications on Manifolds of SU(N) Holonomy}},\ }\href {https://doi.org/10.1016/0370-2693(87)90938-5} {\bibfield  {journal} {\bibinfo  {journal} {Phys. Lett. B}\ }\textbf {\bibinfo {volume} {199}},\ \bibinfo {pages} {380} (\bibinfo {year} {1987})}\BibitemShut {NoStop}%
\bibitem [{Note1()}]{Note1}%
  \BibitemOpen
  \bibinfo {note} {This model also has one modulus in a twisted sector of the orbifold. In \cite {Morros:2026yyi} it was taken to be removed by the orientifold projection. We show in Appendix~\ref {app:parity} that it survives, and we only keep fluxes that make it massive (see Sec.~\ref {sec:pot}).}\BibitemShut {Stop}%
\bibitem [{\citenamefont {Denef}\ and\ \citenamefont {Douglas}(2004)}]{Denef_2004}%
  \BibitemOpen
  \bibfield  {author} {\bibinfo {author} {\bibfnamefont {F.}~\bibnamefont {Denef}}\ and\ \bibinfo {author} {\bibfnamefont {M.~R.}\ \bibnamefont {Douglas}},\ }\bibfield  {title} {\bibinfo {title} {Distributions of flux vacua},\ }\href {https://doi.org/10.1088/1126-6708/2004/05/072} {\bibfield  {journal} {\bibinfo  {journal} {Journal of High Energy Physics}\ }\textbf {\bibinfo {volume} {2004}},\ \bibinfo {pages} {072} (\bibinfo {year} {2004})}\BibitemShut {NoStop}%
\bibitem [{\citenamefont {Baydin}\ \emph {et~al.}(2018)\citenamefont {Baydin}, \citenamefont {Pearlmutter}, \citenamefont {Radul},\ and\ \citenamefont {Siskind}}]{Baydin:2018AD}%
  \BibitemOpen
  \bibfield  {author} {\bibinfo {author} {\bibfnamefont {A.~G.}\ \bibnamefont {Baydin}}, \bibinfo {author} {\bibfnamefont {B.~A.}\ \bibnamefont {Pearlmutter}}, \bibinfo {author} {\bibfnamefont {A.~A.}\ \bibnamefont {Radul}},\ and\ \bibinfo {author} {\bibfnamefont {J.~M.}\ \bibnamefont {Siskind}},\ }\bibfield  {title} {\bibinfo {title} {{Automatic Differentiation in Machine Learning: a Survey}},\ }\href {https://jmlr.org/papers/v18/17-468.html} {\bibfield  {journal} {\bibinfo  {journal} {J. Mach. Learn. Res.}\ }\textbf {\bibinfo {volume} {18}},\ \bibinfo {pages} {1} (\bibinfo {year} {2018})},\ \Eprint {https://arxiv.org/abs/1502.05767} {arXiv:1502.05767} \BibitemShut {NoStop}%
\bibitem [{\citenamefont {Kingma}\ and\ \citenamefont {Ba}(2015)}]{Kingma:2015Adam}%
  \BibitemOpen
  \bibfield  {author} {\bibinfo {author} {\bibfnamefont {D.~P.}\ \bibnamefont {Kingma}}\ and\ \bibinfo {author} {\bibfnamefont {J.}~\bibnamefont {Ba}},\ }\bibfield  {title} {\bibinfo {title} {{Adam: A Method for Stochastic Optimization}},\ }in\ \href@noop {} {\emph {\bibinfo {booktitle} {International Conference on Learning Representations}}}\ (\bibinfo {year} {2015})\ \Eprint {https://arxiv.org/abs/1412.6980} {arXiv:1412.6980 [cs.LG]} \BibitemShut {NoStop}%
\bibitem [{\citenamefont {De~Luca}\ and\ \citenamefont {Silverstein}(2022)}]{DeLuca:2022ECD}%
  \BibitemOpen
  \bibfield  {author} {\bibinfo {author} {\bibfnamefont {G.~B.}\ \bibnamefont {De~Luca}}\ and\ \bibinfo {author} {\bibfnamefont {E.}~\bibnamefont {Silverstein}},\ }\bibfield  {title} {\bibinfo {title} {{Born-Infeld (BI) for AI: Energy-Conserving Descent (ECD) for Optimization}},\ }in\ \href {https://proceedings.mlr.press/v162/de-luca22a.html} {\emph {\bibinfo {booktitle} {Proceedings of the 39th International Conference on Machine Learning}}},\ \bibinfo {series} {Proceedings of Machine Learning Research}, Vol.\ \bibinfo {volume} {162}\ (\bibinfo  {publisher} {PMLR},\ \bibinfo {year} {2022})\ pp.\ \bibinfo {pages} {4918--4936},\ \Eprint {https://arxiv.org/abs/2201.11137} {arXiv:2201.11137 [cs.LG]} \BibitemShut {NoStop}%
\bibitem [{\citenamefont {De~Luca}\ \emph {et~al.}(2023)\citenamefont {De~Luca}, \citenamefont {Gatti},\ and\ \citenamefont {Silverstein}}]{DeLuca:2023ECD}%
  \BibitemOpen
  \bibfield  {author} {\bibinfo {author} {\bibfnamefont {G.~B.}\ \bibnamefont {De~Luca}}, \bibinfo {author} {\bibfnamefont {A.}~\bibnamefont {Gatti}},\ and\ \bibinfo {author} {\bibfnamefont {E.}~\bibnamefont {Silverstein}},\ }\href@noop {} {\bibinfo {title} {{Improving Energy Conserving Descent for Machine Learning: Theory and Practice}}} (\bibinfo {year} {2023}),\ \Eprint {https://arxiv.org/abs/2306.00352} {arXiv:2306.00352 [cs.LG]} \BibitemShut {NoStop}%
\bibitem [{\citenamefont {Bena}\ \emph {et~al.}(2021)\citenamefont {Bena}, \citenamefont {Bl\r{a}b\"ack}, \citenamefont {Gra\~na},\ and\ \citenamefont {L\"ust}}]{Bena:2020xrh}%
  \BibitemOpen
  \bibfield  {author} {\bibinfo {author} {\bibfnamefont {I.}~\bibnamefont {Bena}}, \bibinfo {author} {\bibfnamefont {J.}~\bibnamefont {Bl\r{a}b\"ack}}, \bibinfo {author} {\bibfnamefont {M.}~\bibnamefont {Gra\~na}},\ and\ \bibinfo {author} {\bibfnamefont {S.}~\bibnamefont {L\"ust}},\ }\bibfield  {title} {\bibinfo {title} {{The tadpole problem}},\ }\href {https://doi.org/10.1007/JHEP11(2021)223} {\bibfield  {journal} {\bibinfo  {journal} {JHEP}\ }\textbf {\bibinfo {volume} {11}},\ \bibinfo {pages} {223}},\ \Eprint {https://arxiv.org/abs/2010.10519} {arXiv:2010.10519} \BibitemShut {NoStop}%
\bibitem [{\citenamefont {Bena}\ \emph {et~al.}(2022{\natexlab{a}})\citenamefont {Bena}, \citenamefont {Bl\r{a}b\"ack}, \citenamefont {Gra\~na},\ and\ \citenamefont {L\"ust}}]{Bena:2021wyr}%
  \BibitemOpen
  \bibfield  {author} {\bibinfo {author} {\bibfnamefont {I.}~\bibnamefont {Bena}}, \bibinfo {author} {\bibfnamefont {J.}~\bibnamefont {Bl\r{a}b\"ack}}, \bibinfo {author} {\bibfnamefont {M.}~\bibnamefont {Gra\~na}},\ and\ \bibinfo {author} {\bibfnamefont {S.}~\bibnamefont {L\"ust}},\ }\bibfield  {title} {\bibinfo {title} {{Algorithmically Solving the Tadpole Problem}},\ }\href {https://doi.org/10.1007/s00006-021-01189-6} {\bibfield  {journal} {\bibinfo  {journal} {Adv. Appl. Clifford Algebras}\ }\textbf {\bibinfo {volume} {32}},\ \bibinfo {pages} {7} (\bibinfo {year} {2022}{\natexlab{a}})},\ \Eprint {https://arxiv.org/abs/2103.03250} {arXiv:2103.03250} \BibitemShut {NoStop}%
\bibitem [{\citenamefont {Bena}\ \emph {et~al.}(2022{\natexlab{b}})\citenamefont {Bena}, \citenamefont {Brodie},\ and\ \citenamefont {Gra\~na}}]{Bena:2021qty}%
  \BibitemOpen
  \bibfield  {author} {\bibinfo {author} {\bibfnamefont {I.}~\bibnamefont {Bena}}, \bibinfo {author} {\bibfnamefont {C.}~\bibnamefont {Brodie}},\ and\ \bibinfo {author} {\bibfnamefont {M.}~\bibnamefont {Gra\~na}},\ }\bibfield  {title} {\bibinfo {title} {{D7 moduli stabilization: the tadpole menace}},\ }\href {https://doi.org/10.1007/JHEP01(2022)138} {\bibfield  {journal} {\bibinfo  {journal} {JHEP}\ }\textbf {\bibinfo {volume} {01}},\ \bibinfo {pages} {138}},\ \Eprint {https://arxiv.org/abs/2112.00013} {arXiv:2112.00013} \BibitemShut {NoStop}%
\bibitem [{\citenamefont {Plauschinn}(2022)}]{Plauschinn:2021hkp}%
  \BibitemOpen
  \bibfield  {author} {\bibinfo {author} {\bibfnamefont {E.}~\bibnamefont {Plauschinn}},\ }\bibfield  {title} {\bibinfo {title} {{The tadpole conjecture at large complex-structure}},\ }\href {https://doi.org/10.1007/JHEP02(2022)206} {\bibfield  {journal} {\bibinfo  {journal} {JHEP}\ }\textbf {\bibinfo {volume} {02}},\ \bibinfo {pages} {206}},\ \Eprint {https://arxiv.org/abs/2109.00029} {arXiv:2109.00029} \BibitemShut {NoStop}%
\bibitem [{\citenamefont {L\"ust}(2021)}]{Lust:2021xds}%
  \BibitemOpen
  \bibfield  {author} {\bibinfo {author} {\bibfnamefont {S.}~\bibnamefont {L\"ust}},\ }\href@noop {} {\bibinfo {title} {{Large complex structure flux vacua of IIB and the Tadpole Conjecture}}} (\bibinfo {year} {2021}),\ \Eprint {https://arxiv.org/abs/2109.05033} {arXiv:2109.05033} \BibitemShut {NoStop}%
\bibitem [{\citenamefont {Marchesano}\ \emph {et~al.}(2021)\citenamefont {Marchesano}, \citenamefont {Prieto},\ and\ \citenamefont {Wiesner}}]{Marchesano:2021gyv}%
  \BibitemOpen
  \bibfield  {author} {\bibinfo {author} {\bibfnamefont {F.}~\bibnamefont {Marchesano}}, \bibinfo {author} {\bibfnamefont {D.}~\bibnamefont {Prieto}},\ and\ \bibinfo {author} {\bibfnamefont {M.}~\bibnamefont {Wiesner}},\ }\bibfield  {title} {\bibinfo {title} {{F-theory flux vacua at large complex structure}},\ }\href {https://doi.org/10.1007/JHEP08(2021)077} {\bibfield  {journal} {\bibinfo  {journal} {JHEP}\ }\textbf {\bibinfo {volume} {08}},\ \bibinfo {pages} {077}},\ \Eprint {https://arxiv.org/abs/2105.09326} {arXiv:2105.09326} \BibitemShut {NoStop}%
\bibitem [{\citenamefont {Gra\~na}\ \emph {et~al.}(2022)\citenamefont {Gra\~na}, \citenamefont {Grimm}, \citenamefont {van~de Heisteeg}, \citenamefont {Herraez},\ and\ \citenamefont {Plauschinn}}]{Grana:2022dfw}%
  \BibitemOpen
  \bibfield  {author} {\bibinfo {author} {\bibfnamefont {M.}~\bibnamefont {Gra\~na}}, \bibinfo {author} {\bibfnamefont {T.~W.}\ \bibnamefont {Grimm}}, \bibinfo {author} {\bibfnamefont {D.}~\bibnamefont {van~de Heisteeg}}, \bibinfo {author} {\bibfnamefont {A.}~\bibnamefont {Herraez}},\ and\ \bibinfo {author} {\bibfnamefont {E.}~\bibnamefont {Plauschinn}},\ }\bibfield  {title} {\bibinfo {title} {{The tadpole conjecture in asymptotic limits}},\ }\href {https://doi.org/10.1007/JHEP08(2022)237} {\bibfield  {journal} {\bibinfo  {journal} {JHEP}\ }\textbf {\bibinfo {volume} {08}},\ \bibinfo {pages} {237}},\ \Eprint {https://arxiv.org/abs/2204.05331} {arXiv:2204.05331} \BibitemShut {NoStop}%
\bibitem [{\citenamefont {Tsagkaris}\ and\ \citenamefont {Plauschinn}(2023)}]{Tsagkaris:2022apo}%
  \BibitemOpen
  \bibfield  {author} {\bibinfo {author} {\bibfnamefont {K.}~\bibnamefont {Tsagkaris}}\ and\ \bibinfo {author} {\bibfnamefont {E.}~\bibnamefont {Plauschinn}},\ }\bibfield  {title} {\bibinfo {title} {{Moduli stabilization in type IIB orientifolds at h$^{2,1}$ = 50}},\ }\href {https://doi.org/10.1007/JHEP03(2023)049} {\bibfield  {journal} {\bibinfo  {journal} {JHEP}\ }\textbf {\bibinfo {volume} {03}},\ \bibinfo {pages} {049}},\ \Eprint {https://arxiv.org/abs/2207.13721} {arXiv:2207.13721} \BibitemShut {NoStop}%
\bibitem [{\citenamefont {Coudarchet}\ \emph {et~al.}(2023)\citenamefont {Coudarchet}, \citenamefont {Marchesano}, \citenamefont {Prieto},\ and\ \citenamefont {Urkiola}}]{Coudarchet:2023mmm}%
  \BibitemOpen
  \bibfield  {author} {\bibinfo {author} {\bibfnamefont {T.}~\bibnamefont {Coudarchet}}, \bibinfo {author} {\bibfnamefont {F.}~\bibnamefont {Marchesano}}, \bibinfo {author} {\bibfnamefont {D.}~\bibnamefont {Prieto}},\ and\ \bibinfo {author} {\bibfnamefont {M.~A.}\ \bibnamefont {Urkiola}},\ }\bibfield  {title} {\bibinfo {title} {{Symmetric fluxes and small tadpoles}},\ }\href {https://doi.org/10.1007/JHEP08(2023)016} {\bibfield  {journal} {\bibinfo  {journal} {JHEP}\ }\textbf {\bibinfo {volume} {08}},\ \bibinfo {pages} {016}},\ \Eprint {https://arxiv.org/abs/2304.04789} {arXiv:2304.04789} \BibitemShut {NoStop}%
\bibitem [{\citenamefont {Braun}\ \emph {et~al.}(2023)\citenamefont {Braun}, \citenamefont {Fraiman}, \citenamefont {Gra\~na}, \citenamefont {L\"ust},\ and\ \citenamefont {Parra~de Freitas}}]{Braun:2023pzd}%
  \BibitemOpen
  \bibfield  {author} {\bibinfo {author} {\bibfnamefont {A.~P.}\ \bibnamefont {Braun}}, \bibinfo {author} {\bibfnamefont {B.}~\bibnamefont {Fraiman}}, \bibinfo {author} {\bibfnamefont {M.}~\bibnamefont {Gra\~na}}, \bibinfo {author} {\bibfnamefont {S.}~\bibnamefont {L\"ust}},\ and\ \bibinfo {author} {\bibfnamefont {H.}~\bibnamefont {Parra~de Freitas}},\ }\bibfield  {title} {\bibinfo {title} {{Tadpoles and gauge symmetries}},\ }\href {https://doi.org/10.1007/JHEP08(2023)134} {\bibfield  {journal} {\bibinfo  {journal} {JHEP}\ }\textbf {\bibinfo {volume} {08}},\ \bibinfo {pages} {134}},\ \Eprint {https://arxiv.org/abs/2304.06751} {arXiv:2304.06751} \BibitemShut {NoStop}%
\bibitem [{\citenamefont {Braun}\ and\ \citenamefont {Valandro}(2021)}]{Braun:2020jrx}%
  \BibitemOpen
  \bibfield  {author} {\bibinfo {author} {\bibfnamefont {A.~P.}\ \bibnamefont {Braun}}\ and\ \bibinfo {author} {\bibfnamefont {R.}~\bibnamefont {Valandro}},\ }\bibfield  {title} {\bibinfo {title} {{$G_{4}$ flux, algebraic cycles and complex structure moduli stabilization}},\ }\href {https://doi.org/10.1007/JHEP01(2021)207} {\bibfield  {journal} {\bibinfo  {journal} {JHEP}\ }\textbf {\bibinfo {volume} {01}},\ \bibinfo {pages} {207}},\ \Eprint {https://arxiv.org/abs/2009.11873} {arXiv:2009.11873} \BibitemShut {NoStop}%
\bibitem [{\citenamefont {Braun}\ \emph {et~al.}(2024)\citenamefont {Braun}, \citenamefont {Fortin}, \citenamefont {Garcia},\ and\ \citenamefont {Loyola}}]{Braun:2023edp}%
  \BibitemOpen
  \bibfield  {author} {\bibinfo {author} {\bibfnamefont {A.~P.}\ \bibnamefont {Braun}}, \bibinfo {author} {\bibfnamefont {H.}~\bibnamefont {Fortin}}, \bibinfo {author} {\bibfnamefont {D.~L.}\ \bibnamefont {Garcia}},\ and\ \bibinfo {author} {\bibfnamefont {R.~V.}\ \bibnamefont {Loyola}},\ }\href@noop {} {\bibinfo {title} {{More on $G$-flux and General Hodge Cycles on the Fermat Sextic}}} (\bibinfo {year} {2024}),\ \Eprint {https://arxiv.org/abs/2401.00470} {arXiv:2401.00470} \BibitemShut {NoStop}%
\bibitem [{Note2()}]{Note2}%
  \BibitemOpen
  \bibinfo {note} {We define $N_{\protect \rm flux}$ in the covering space, as in \cite {Becker:2006ks}, which accounts for the factor of $2$ relative to \cite {Bena:2020xrh}.}\BibitemShut {Stop}%
\bibitem [{\citenamefont {L\"ust}\ and\ \citenamefont {Wiesner}(2023)}]{Lust:2022mhk}%
  \BibitemOpen
  \bibfield  {author} {\bibinfo {author} {\bibfnamefont {S.}~\bibnamefont {L\"ust}}\ and\ \bibinfo {author} {\bibfnamefont {M.}~\bibnamefont {Wiesner}},\ }\bibfield  {title} {\bibinfo {title} {{The tadpole conjecture in the interior of moduli space}},\ }\href {https://doi.org/10.1007/JHEP12(2023)029} {\bibfield  {journal} {\bibinfo  {journal} {JHEP}\ }\textbf {\bibinfo {volume} {12}},\ \bibinfo {pages} {029}},\ \Eprint {https://arxiv.org/abs/2211.05128} {arXiv:2211.05128} \BibitemShut {NoStop}%
\bibitem [{\citenamefont {De~Luca}\ and\ \citenamefont {Rajaguru}()}]{toappear}%
  \BibitemOpen
  \bibfield  {author} {\bibinfo {author} {\bibfnamefont {G.~B.}\ \bibnamefont {De~Luca}}\ and\ \bibinfo {author} {\bibfnamefont {M.}~\bibnamefont {Rajaguru}},\ }\href@noop {} {}\bibinfo {note} {In preparation}\BibitemShut {NoStop}%
\bibitem [{Note3()}]{Note3}%
  \BibitemOpen
  \bibinfo {note} {Without the $z^2$ factor, $g$ acts as $-1$ on $dx_1\wedge \protect \dots \wedge dx_6$, and the orbifold action in the Ramond sector would have to be dressed with an additional sign.}\BibitemShut {Stop}%
\bibitem [{\citenamefont {Brunner}\ \emph {et~al.}(2007)\citenamefont {Brunner}, \citenamefont {Hori}, \citenamefont {Hosomichi},\ and\ \citenamefont {Walcher}}]{Brunner:2004}%
  \BibitemOpen
  \bibfield  {author} {\bibinfo {author} {\bibfnamefont {I.}~\bibnamefont {Brunner}}, \bibinfo {author} {\bibfnamefont {K.}~\bibnamefont {Hori}}, \bibinfo {author} {\bibfnamefont {K.}~\bibnamefont {Hosomichi}},\ and\ \bibinfo {author} {\bibfnamefont {J.}~\bibnamefont {Walcher}},\ }\bibfield  {title} {\bibinfo {title} {{Orientifolds of Gepner Models}},\ }\href {https://doi.org/10.1088/1126-6708/2007/02/001} {\bibfield  {journal} {\bibinfo  {journal} {JHEP}\ }\textbf {\bibinfo {volume} {02}},\ \bibinfo {pages} {001}},\ \Eprint {https://arxiv.org/abs/hep-th/0401137} {arXiv:hep-th/0401137} \BibitemShut {NoStop}%
\bibitem [{\citenamefont {Hori}\ and\ \citenamefont {Walcher}(2008)}]{Hori:2006ic}%
  \BibitemOpen
  \bibfield  {author} {\bibinfo {author} {\bibfnamefont {K.}~\bibnamefont {Hori}}\ and\ \bibinfo {author} {\bibfnamefont {J.}~\bibnamefont {Walcher}},\ }\bibfield  {title} {\bibinfo {title} {{D-brane Categories for Orientifolds: The Landau-Ginzburg Case}},\ }\href {https://doi.org/10.1088/1126-6708/2008/04/030} {\bibfield  {journal} {\bibinfo  {journal} {JHEP}\ }\textbf {\bibinfo {volume} {04}},\ \bibinfo {pages} {030}},\ \Eprint {https://arxiv.org/abs/hep-th/0606179} {arXiv:hep-th/0606179} \BibitemShut {NoStop}%
\bibitem [{Note4()}]{Note4}%
  \BibitemOpen
  \bibinfo {note} {In this construction, we use the freedom in choosing $B$ to minimize the absolute values of the elements of the $Q$ matrix, in order to explore the region $Y\leqslant 36$ without relying on large $z$ values.}\BibitemShut {Stop}%
\bibitem [{Note5()}]{Note5}%
  \BibitemOpen
  \bibinfo {note} {A program evaluating the loss is composed of elementary operations with known derivatives; autodiff combines them through the chain rule, yielding derivatives of the output that are exact up to floating-point accuracy.}\BibitemShut {Stop}%
\bibitem [{\citenamefont {Kleinberg}\ \emph {et~al.}(2018)\citenamefont {Kleinberg}, \citenamefont {Li},\ and\ \citenamefont {Yuan}}]{Kleinberg:2018Escape}%
  \BibitemOpen
  \bibfield  {author} {\bibinfo {author} {\bibfnamefont {B.}~\bibnamefont {Kleinberg}}, \bibinfo {author} {\bibfnamefont {Y.}~\bibnamefont {Li}},\ and\ \bibinfo {author} {\bibfnamefont {Y.}~\bibnamefont {Yuan}},\ }\bibfield  {title} {\bibinfo {title} {{An Alternative View: When Does SGD Escape Local Minima?}},\ }in\ \href {https://proceedings.mlr.press/v80/kleinberg18a.html} {\emph {\bibinfo {booktitle} {Proceedings of the 35th International Conference on Machine Learning}}},\ \bibinfo {series} {Proceedings of Machine Learning Research}, Vol.~\bibinfo {volume} {80}\ (\bibinfo  {publisher} {PMLR},\ \bibinfo {year} {2018})\ pp.\ \bibinfo {pages} {2698--2707},\ \Eprint {https://arxiv.org/abs/1802.06175} {arXiv:1802.06175} \BibitemShut {NoStop}%
\bibitem [{\citenamefont {De~Luca}\ \emph {et~al.}(2025)\citenamefont {De~Luca}, \citenamefont {Nachman}, \citenamefont {Silverstein},\ and\ \citenamefont {Zheng}}]{DeLuca:2025Inference}%
  \BibitemOpen
  \bibfield  {author} {\bibinfo {author} {\bibfnamefont {G.~B.}\ \bibnamefont {De~Luca}}, \bibinfo {author} {\bibfnamefont {B.}~\bibnamefont {Nachman}}, \bibinfo {author} {\bibfnamefont {E.}~\bibnamefont {Silverstein}},\ and\ \bibinfo {author} {\bibfnamefont {H.}~\bibnamefont {Zheng}},\ }\href@noop {} {\bibinfo {title} {{Optimizers for Stabilizing Likelihood-free Inference}}} (\bibinfo {year} {2025}),\ \Eprint {https://arxiv.org/abs/2501.18419} {arXiv:2501.18419 [hep-ph]} \BibitemShut {NoStop}%
\bibitem [{Note6()}]{Note6}%
  \BibitemOpen
  \bibinfo {note} {They were 258 but 20 were rediscovered}\BibitemShut {NoStop}%
\bibitem [{\citenamefont {Hosomichi}(2007)}]{Hosomichi:2006yj}%
  \BibitemOpen
  \bibfield  {author} {\bibinfo {author} {\bibfnamefont {K.}~\bibnamefont {Hosomichi}},\ }\bibfield  {title} {\bibinfo {title} {{Permutation Orientifolds of Gepner Models}},\ }\href {https://doi.org/10.1088/1126-6708/2007/01/081} {\bibfield  {journal} {\bibinfo  {journal} {JHEP}\ }\textbf {\bibinfo {volume} {01}},\ \bibinfo {pages} {081}},\ \Eprint {https://arxiv.org/abs/hep-th/0612109} {arXiv:hep-th/0612109} \BibitemShut {NoStop}%
\end{thebibliography}%

\appendix

\section{More details on the numerical searches}\label{app:numdetails}
\subsection{First search: the tadpole bound}\label{app:numdetails-1}

In this search, we targeted all $y = 8, \dots, 23$, with 360 trajectories for each of them.
For each of these 16 choices for $y$, we tried all the combinations $\xi \in \{ 0.003, 0.03, 0.01\}$ and $\lambda_1 \in \{1,10\}$, while fixing $\lambda_2 = 10 $. This gives us in total 96 configurations to try. For each of them, we performed 60 optimizer starts, with different hyperparameters.  We allocated 12 Adam and 48 ECD runs for each of these combinations, with different hyperparameters. This results in 5760 trajectories, each of which was given 1 CPU hour.

\subsection{Second search: isolated vacua}\label{app:numdetails-2}

 We searched 15 fixed flux sectors, using continuous-charge fractions
$f\in\{1/4,1/2,1\}$. We tried all combinations of
$\xi\in\{0.003,0.01,0.03\}$ and $\lambda_1\in\{1,10\}$, while fixing
$\lambda_2=10$. These six loss settings were combined with 48 ECD
hyperparameter settings and four Adam learning rates, giving 288 ECD
configurations and 24 Adam configurations. We distributed 16,000
trajectories across the sectors, charge fractions, and initialization
families, allocating approximately 80\% to ECD and 20\% to Adam.
Each trajectory used one CPU with a two-hour search budget, including
integer recovery.
All the random-start successes
came from the interior charge fractions $f=1/4$ or $1/2$, and none from $f=1$.

\subsection{Integer random walk}\label{app:numdetails-3}

For each starting point, we tried 64 repair pairs, 28 selected among the ones that change the tadpole condition the most, and 36 randomly chosen ones. Among the integer solutions, we uniformly sampled at most 16 candidates $\tilde x_0$.
We stopped a single walk after 30 mins, and we started the  walk twice from each of vacua in the initial pool, once with temperature $T = 2$ and once with temperature $T = 6$, for a total of 8064 CPU hours.
\section{Orientifold projection and the twisted modulus}
\label{app:parity}
In this Appendix, we address the issue of whether the twisted modulus survives the undressed orientifold projection of Sec.~\ref{sec:pot}, that is, the parity $\mathcal P$ without dressing by the quantum symmetry. 

We label the states in terms of the minimal-model factors. A factor of degree $d$ has representations labeled by $(l,m,s)$, with $ 0\le l \le d-2$, $m$ mod $2d$, $s$ mod $4$, $l+m+s$ even and $(l,m,s)\simeq(d-2-l,m+d,s+2)$. Closed string states are $|(l,m,s)\otimes(l,\tilde m,\tilde s)\rangle$ and the chiral primary $x^k$ has  left- and right-moving labels $(k,k,0)$. The $83$ deformations $\mathbf x^{\bk}$   therefore correspond to the states 
\begin{equation}
|\bk\rangle=\bigotimes_{i=1}^{6}
|(k_i,k_i,0)\otimes(k_i,k_i,0)\rangle
\otimes|(0,0,0)\otimes(0,0,0)\rangle_z .
\end{equation}
The element $g^3$ flips the sign of $(x_{4,5,6})$ and $z$ and leaves $(x_{1,2,3})$ invariant. In its twisted sector $m-\tilde m=6$ mod $2d$ in every factor. The twisted marginal state $T$ of Sec.~\ref{sec:pot} is therefore
\be
\begin{aligned}
|T\rangle={}&|(0,0,0)\otimes(0,0,0)\rangle^{\otimes 3}\\
&\otimes|(2,2,0)\otimes(2,-4,2)\rangle^{\otimes 3}\\
&\otimes|(0,0,0)\otimes(0,-2,2)\rangle_z .
\end{aligned}
\ee
It is not polynomial in the fields and hence the action of $\mathcal P$ cannot be read off from the action of $\sigma$ on monomials. 

On a single factor the parity acts as \cite{Hosomichi:2006yj}
\be \label{eq:Paction}
\mathcal P\,|(l,m,s)\otimes(l,\tilde m,\tilde s)\rangle
=e^{i\pi m/d}\,p_{s,\tilde s}\,
|(l,\tilde m,\tilde s)\otimes(l,m,s)\rangle ,
\ee
where the values needed here are $p_{0,0}=1$ and $p_{0,2}=-i$. For the untwisted states, 
\be
\mathcal P\,|\bk\rangle=e^{i\pi\sum_i k_i/d_i}\,|\bk\rangle
=-\,|\bk\rangle ,
\ee
the same sign as $\mathcal W_0$ itself. The $83$ deformations thus transform like $\mathcal W_0$ and are not projected out, so a marginal state survives the projection if and only if its eigenvalue under $\mathcal P$ is $-1$. In the case of $|T\rangle$, the factors of $x_{1,2,3}$ contribute $1$, each factor
of $x_{4,5,6}$ contributes $e^{i\pi/3}(-i)$, and the $z$ factor contributes $-i$. Therefore
\be
\mathcal P\,|T\rangle=e^{i\pi}(-i)^4\,|T\rangle=-\,|T\rangle ,
\label{eq:PT}
\ee
where we have used the identification $(l,m,s)\simeq(d-2-l,m+d,s+2)$ on both labels.

All $84$ complex-structure moduli therefore survive the projection. For the parity considered here the O-plane carries $-36$ units of D3-brane charge \cite{Morros:2026yyi}. In \cite{Morros:2026yyi}, the action of this parity on the twisted  sector was fixed by a choice, which then gives $83$ moduli; with the action determined by \eqref{eq:Paction} we find $84$. 

\end{document}